\documentclass[
 reprint,
 superscriptaddress,
 amsmath,amssymb,
 prb,
]{revtex4-2}

\usepackage{amsthm,mathtools,bm}
\usepackage{graphicx}

\makeatletter
\newcounter{algorithm}
\renewcommand\thealgorithm{\arabic{algorithm}}
\def\ext@algorithm{loa}
\def\fname@algorithm{Algorithm}
\def\fps@algorithm{tbp}
\def\ftype@algorithm{8}
\def\fnum@algorithm{\fname@algorithm~\thealgorithm}
\expandafter\newbox\csname fbox@\ftype@algorithm\endcsname
\expandafter\setbox\csname fbox@\ftype@algorithm\endcsname\hbox{}

\newenvironment{algorithm*}{\@dblfloat{algorithm}}{\end@dblfloat}
\makeatother
\usepackage{algpseudocode}
\usepackage{booktabs}
\usepackage{microtype}
\usepackage{xcolor}
\usepackage{hyperref}
\usepackage{cleveref}
\crefname{figure}{Fig.}{Figs.}\Crefname{figure}{Figure}{Figures}
\crefname{table}{Table}{Tables}\Crefname{table}{Table}{Tables}
\crefname{section}{Sec.}{Secs.}\Crefname{section}{Section}{Sections}
\crefname{subsection}{Sec.}{Secs.}\Crefname{subsection}{Section}{Sections}
\crefname{subsubsection}{Sec.}{Secs.}\Crefname{subsubsection}{Section}{Sections}
\crefname{equation}{Eq.}{Eqs.}\Crefname{equation}{Equation}{Equations}
\crefname{algorithm}{Algorithm}{Algorithms}
\crefname{paragraph}{appendix}{appendices}

\usepackage{orcidlink}
\usepackage{physics}
\definecolor{linkred}{RGB}{220,40,30}
\definecolor{citeblue}{RGB}{50,150,215}
\definecolor{urlpink}{RGB}{200,45,120}
\hypersetup{colorlinks=true, linkcolor=linkred, citecolor=citeblue, urlcolor=urlpink}
\graphicspath{{figures/}}

\makeatletter
\providecommand{\E}{\mathbb{E}}
\providecommand{\Var}{\operatorname{Var}}

\providecommand{\bra}[1]{\langle #1|}
\providecommand{\ket}[1]{|#1\rangle}
\providecommand{\braket}[2]{\langle #1|#2\rangle}
\providecommand{\pr}{\psi_{\rm RBM}}

\@ifundefined{proposition}{}{}
\@ifundefined{lemma}{}{}
\@ifundefined{proposition*}{%
  \newenvironment{proposition*}[1][]{\par\medskip\noindent\textbf{Proposition}%
    \if\relax\detokenize{#1}\relax\else\ (#1)\fi\textbf{.}\ \itshape}{\par\medskip}}{}
\@ifundefined{proof}{%
  }{}
\@ifundefined{crefname}{}{\crefname{proposition}{Proposition}{Propositions}\crefname{lemma}{Lemma}{Lemmas}}
\makeatother

\newcommand{\IU}{Department of Chemistry, Indiana University, Bloomington, IN 47405, USA}
\newcommand{\NCSU}{Department of Physics and Astronomy, North Carolina State University, Raleigh, NC 27607, USA}

\crefname{apptable}{Appendix Table}{Appendix Tables}\Crefname{apptable}{Appendix Table}{Appendix Tables}\crefname{appfigure}{Appendix Fig.}{Appendix Figs.}\Crefname{appfigure}{Appendix Figure}{Appendix Figures} \crefname{appendix}{Appendix}{Appendices}\crefname{subappendix}{Appendix}{Appendices}\crefname{subsubappendix}{Appendix}{Appendices}

\begin{document}
\let\OrigAddContentsLine\addcontentsline
\renewcommand{\addcontentsline}[3]{}
\title{Sampling Pauli-Propagated Operators with Neural Quantum States: Real-Time Correlations and Excitation Spectra of 2D Quantum Magnets}
\author{Arnab Bachhar\orcidlink{0009-0000-1170-0078}}
\affiliation{\IU}
\author{Tushar Kumar Jain\orcidlink{0009-0003-6843-2870}}
\affiliation{\IU}
\author{Raghav G. Jha\orcidlink{0000-0003-2933-0102}}
\affiliation{\NCSU}
\author{Alexander F. Kemper\orcidlink{0000-0002-5426-5181}}
\affiliation{\NCSU}
\author{Nicholas J. Mayhall\orcidlink{0000-0002-1312-9781}}
\affiliation{\IU}
\date{\today}


\begin{abstract}
The excitation spectrum of a quantum magnet, which neutron scattering measures, follows from its real-time ground-state spin correlations.
Computing these correlations in 2D is hard because it requires both an accurate correlated ground state and its time evolution.
Quantum Monte Carlo (QMC) has a sign problem for frustrated magnets and yields only imaginary-time data, while matrix-product states (MPS) are limited by entanglement across the lattice width. Neural quantum states (NQS) describe frustrated ground states well but accumulate errors when evolved in time.
We introduce PP-NQS, which splits the problem: Pauli propagation (PP), developed for quantum-circuit simulation, evolves the spin operator, while an NQS represents the ground state and is never evolved.
The two are joined by a Monte Carlo average that needs only ratios of NQS amplitudes. Because Pauli strings that flip the same spins share one ratio, the network is evaluated once per group of strings rather than once per string, reducing the number of evaluations significantly. 
For the exact operator, the per-sample variance of this estimator is at most one at all times, however many strings the operator contains.
Because the NQS is exactly translation invariant, one propagated operator yields every momentum.
For sign-problem-free models (lattices of up to 900 spins for critical transverse field Ising model), PP-NQS follows published QMC and neural-network results, including the few-percent zone-boundary dip of the square Heisenberg lattice.
For the frustrated $J_1$--$J_2$ model at $J_2/J_1=0.5$, it follows the exact real-time signal of the $6\times6$ lattice and recovers the known gap at $\mathrm M$ on $10\times10$ lattice beyond the reach of exact diagonalization and QMC.
\end{abstract}
\maketitle

\section{Introduction}
\label{sec:intro}

Much of what we know about a quantum magnet comes from how it responds when it is disturbed.
Inelastic neutron scattering measures this response as the dynamical spin structure factor $S(\mathbf k,\omega)$, which describes how strongly the magnet absorbs energy $\omega$ at momentum $\mathbf k$~\cite{VanHove1954magn,Lovesey1984,Squires2012}.
It plays the same role that an absorption spectrum plays for a molecule, except that there is one spectrum for each momentum, with sharp peaks indicating long-lived collective excitations and broad features indicating excitations that decay or appear in groups.
The structure factor is the Fourier transform, in space and time, of the ground-state correlation function
\begin{equation}
C^{xx}_{ij}(t)=\bra{\psi_0}\hat O^x_i(t)\,\hat O^x_j\ket{\psi_0},
\quad
\hat O^x_i(t)=e^{iHt}\hat O^x_ie^{-iHt},
\label{eq:intro-corr}
\end{equation}
where $\ket{\psi_0}$ is the ground state and $\hat O^x_i=X_i$ is the Pauli operator on spin $i$; $C^{zz}_{ij}(t)$ is defined analogously with $\hat O^z_i=Z_i$.
Computing \cref{eq:intro-corr} therefore requires both an accurate ground state and its real-time dynamics.
Each of these is already difficult in two dimensions, and both become harder for frustrated magnets, in which competing interactions cannot all be satisfied at once.

The established numerical methods each handle one of these two requirements better than the other.
Quantum Monte Carlo (QMC) gives the ground-state properties of unfrustrated magnets with only statistical error~\cite{Sandvik1997,Sandvik2005,Sandvik2026}, but frustration makes its sampling weights negative, which is the well-known sign problem~\cite{TroyerWiese2005}.
Even when there is no sign problem, QMC produces correlations in imaginary time, and converting these to real frequencies is numerically ill conditioned~\cite{JarrellGubernatis1996}.
Matrix-product states (MPS) avoid the sign problem, but because they arrange the sites of a two-dimensional lattice along a one-dimensional path, their bond dimension grows quickly with the width of the lattice~\cite{White1992,StoudenmireWhite2012} and grows even further during time evolution~\cite{WhiteFeiguin2004}.

A more recent alternative that is not tied to a one-dimensional ordering is the neural quantum state (NQS), in which a neural network serves as an approximation of the wavefunction~\cite{CarleoTroyer2017}.
Neural quantum states have recently been shown to give accurate ground states of frustrated magnets~\cite{Choo2019,NomuraImada2021,Roth2023,ChenHeyl2024}, with impressive results on lattices as large as $20\times20$~\cite{Viteritti2026}.
However, evolving an NQS in time is more difficult than computing its ground state.
The standard approach, the time-dependent variational principle (TDVP), updates the network parameters at every time step by solving a noisy, ill-conditioned linear system, and the sampling and variational errors of each step compound and are inherited by all later steps~\cite{SchmittHeyl2020,Hofmann2022,Sinibaldi2023}. The largest two-dimensional demonstrations have so far been for Ising-type models~\cite{SchmittHeyl2020,MendesSantos2023}.
However, if only frequency-domain information is needed, approximate excited-state ansätze, such as Gutzwiller-projected particle--hole excitations~\cite{LiYang2010,FerrariParolaSorellaBecca2018}, the excitation ansatz for projected entangled-pair states~\cite{Vanderstraeten2019,PonsioenCorboz2020}, or quasiparticle neural quantum states~\cite{BaldelliVicentini2026}, give spectra on large lattices, up to $22\times22$ for the frustrated $J_1$--$J_2$ model~\cite{FerrariBecca2018} and $48\times48$ for the square-lattice Heisenberg model~\cite{BaldelliVicentini2026}.


In contrast to the above approaches that focus on state evolution, Pauli propagation, developed for the classical simulation of quantum circuits, evolves an operator instead of a state~\cite{begusicFastClassicalSimulation2023,begusicFastConvergedClassical2023,rallSimulationQubitQuantum2019,schusterOperatorGrowthOpen2022,Rudolph2025,BegusicChan2025}.
It expresses the evolving operator as a sum of Pauli strings, which are products of single-spin Pauli operators, then applies the trotterized Hamiltonian one small rotation at a time and discards the strings whose coefficients become negligible.
Because its cost depends on how far the operator has spread and not on how entangled the state is, the method has been applied successfully to the real-time dynamics of spin models~\cite{BegusicChan2025,CAMPSPP} and to the ground-state energies of strongly correlated systems~\cite{shrikhande2026pauli}.
Its cost is instead set by the nonstabilizerness, or magic, that the dynamics generates in the evolved operator~\cite{Dowling2025}, a limitation that is not always milder than the entanglement growth that limits tensor-network state evolution, but that is a different one and may be advantageous for dynamics that is strongly entangling yet generates little magic.

Pauli propagation does not, however, provide a correlated ground state in which to evaluate the evolved operator.
For the problems of interest here, the number of Pauli strings in the evolved operator quickly becomes very large, reaching $10^8$--$10^9$ within the short times that we consider, and \cref{eq:intro-corr} requires the ground-state expectation value at each time step.
While these expectation values are trivial for a product or stabilizer state, a correlated ground state (such as a tensor-network used in our recent work~\cite{CAMPSPP}) makes the computation of expectation values much more expensive.

\begin{figure*}[t]
\centering
\includegraphics[width=\linewidth]{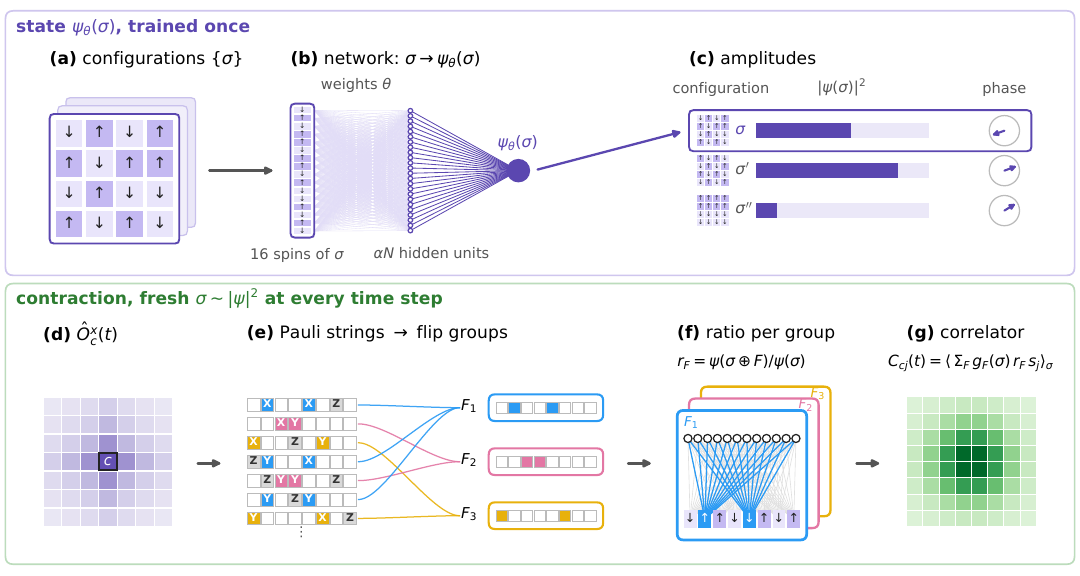}
\caption{The PP-NQS method.
Top row: the ground state is trained once and then held fixed.
(a)~Spin configurations $\sigma$, each of which assigns up or down to every lattice site.
(b)~A neural network with parameters $\theta$ and $\alpha N$ hidden units maps a configuration $\sigma$ to its wavefunction amplitude $\psi_\theta(\sigma)$.
(c)~The same network gives the amplitude of every configuration (the values shown are illustrative). The magnitudes $|\psi|^2$ define the probability used for sampling, and the phases carry the sign structure.
Bottom row: the time dependence is carried entirely by the operator.
(d)~The operator $\hat O^x_c(t)=e^{iHt}\hat O^x_ce^{-iHt}$ spreads outward from the source site $c$, and Pauli propagation stores it as a sum of Pauli strings.
(e)~Each string (schematic) flips the spins on its $X$ and $Y$ sites (colored). Strings that flip the same set of sites $F$ form one flip group, and their coefficients and signs are summed into a single number $g_F(\sigma)$.
(f)~Each flip group requires one amplitude ratio $r_F=\psi(\sigma\oplus F)/\psi(\sigma)$, where $\sigma\oplus F$ denotes $\sigma$ with the spins in $F$ flipped. The network provides this ratio cheaply because only the flipped spins change its inputs (blue lines).
(g)~Summing $g_F(\sigma)\,r_F\,s_j$ over the flip groups, where $s_j=\pm1$ is the spin at site $j$ after the flips (in the $zz$ channel; in the $xx$ channel the flip of site $j$ enters $r_F$ instead), and averaging over the sampled configurations gives the correlation $C_{cj}(t)$ between the source $c$ and every site $j$, and a Fourier transform over $j$ then gives $C(\mathbf k,t)$ at every momentum $\mathbf k$.}
\label{fig:schematic}
\end{figure*}

In this paper, we combine Pauli propagation for the operator dynamics with NQS ground states, so that each one covers the weakness of the other.
Since \cref{eq:intro-corr} contains one time-dependent operator and one time-independent state, we assign the operator to Pauli propagation and the state to an NQS that is trained once and never evolved (\cref{fig:schematic}).
We refer to this combination as PP-NQS, and it has three main properties that make it practical and efficient.
First, the operator and the state are joined by an ordinary Monte Carlo average over spin configurations.
Because a Pauli string maps each spin configuration to exactly one other configuration, each string requires only a ratio of two wavefunction amplitudes, which is the same quantity that variational Monte Carlo uses to compute an energy.
All of the strings are summed within each sample, rather than estimated one at a time, and as a result the variance of the estimator is at most one for the exact evolved operator, no matter how many strings it contains.
Second, because the NQS is exactly translation invariant, a single operator that starts on one site yields the correlation function at every momentum.
Third, the sources of error can be evaluated and controlled separately from one another.
The ground state is checked before it is used, the truncation of the operator is monitored through the weight that it discards, and the sampling error is purely statistical and does not propagate from one time step to the next.

\begin{figure*}[t]
\centering
\includegraphics[width=\linewidth]{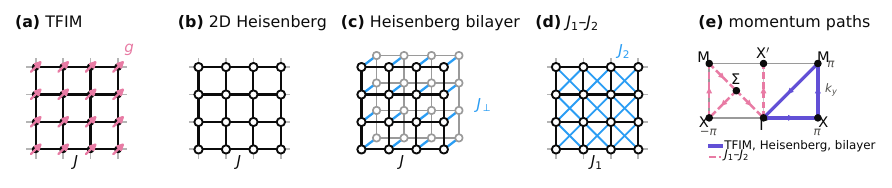}
\caption{Models studied.
(a)~Transverse-field Ising model (TFIM), $H=-J\sum_{\langle i,j\rangle}Z_iZ_j-g\sum_iX_i$, at its critical field $g_c\approx3.044$~\cite{BloteDeng2002}.
(b)~Square-lattice Heisenberg model, \cref{eq:ham}, with nearest-neighbor coupling $J$.
(c)~Heisenberg bilayer, which consists of two square-lattice layers with coupling $J$ within each layer and $J_\perp=J$ between them (blue).
(d)~$J_1$--$J_2$ model with nearest-neighbor coupling $J_1$ and diagonal coupling $J_2$ (blue), at $J_2/J_1=0.2$, $0.3$, and $0.5$.
(e)~Momentum space of the square lattice. Each momentum $\mathbf k=(k_x,k_y)$ labels a spatial pattern, and the labeled points are $\Gamma=(0,0)$, $\mathrm X=(\pi,0)$, $\mathrm X'=(0,\pi)$, $\mathrm M=(\pi,\pi)$, and $\Sigma=(\pi/2,\pi/2)$. The spectra are plotted along the path $\Gamma$--X--M--$\Gamma$ (solid) or, for the $J_1$--$J_2$ model, along $\Sigma$--X--M--$\Sigma$--$\Gamma$--$\mathrm X'$ (dashed, following Ref.~\cite{FerrariBecca2018}), drawn mirrored ($k_x\to-k_x$), which is equivalent by symmetry.}
\label{fig:lattices}
\end{figure*}

We test PP-NQS on four families of spin models (\cref{fig:lattices}).
On 16-site lattices, where exact dynamics is available, the excitation energies agree to within a few hundredths of $J$ with those obtained by fitting the exact dynamics in the same way, and on the square-lattice Heisenberg model the method reproduces a subtle, few-percent feature of the spectrum that is known from experiment and previous QMC studies.
For the frustrated $J_1$--$J_2$ model, we validate the method at the most frustrated coupling against the exact real-time signal of the $6\times6$ lattice and then extend to beyond exactly solvable $10\times10$ lattices, where it recovers the known gap at $\mathrm M$.
The main limitation is the rapid growth of the Pauli-string expansion, which restricts the accessible time window. 
Nonetheless, within this window, we are able to resolve the dominant low-energy excitation at each momentum, but not the full spectrum.
We also note that variational excited-state calculations currently reach larger lattices than we do here~\cite{FerrariBecca2018}, but they treat each momentum separately, whereas PP-NQS obtains every momentum from a single propagated operator.
What PP-NQS also offers in return is a real-time signal that requires neither a model of the excited states nor a conversion from imaginary time, and that can be compared point by point with exact dynamics.
The remainder of the paper is organized as follows.
We describe the method in \cref{sec:method}, and we validate it, present the applications, and compare it with the alternatives in \cref{sec:res}, while the appendices contain the derivations and the tests of the method. The Supplemental Material contains the details of the variational Monte Carlo optimization, Pauli propagation, and spectral extraction, the complete detailed results for every model, the cost analysis, and further comparisons with TDVP.

\section{Theory}
\label{sec:method}
PP-NQS computes the correlation function in three steps: Pauli propagation evolves the spin operator (\cref{sec:m-pp}), a neural quantum state represents the ground state (\cref{sec:m-nqs}), and a Monte Carlo average joins the two (\cref{sec:m-contract}); excitation energies are then extracted from the resulting short-time signal (\cref{sec:m-extract}).
Derivations and tests of each step are given in the appendices and the Supplemental Material.
\subsection{Models and correlation functions}
\label{sec:m-corr}
Most of the models that we consider are spin-$\tfrac12$ Heisenberg antiferromagnets,
\begin{equation}
H=\sum_{\langle i,j\rangle}J_{ij}\,(X_iX_j+Y_iY_j+Z_iZ_j)
=4\sum_{\langle i,j\rangle}J_{ij}\,\mathbf S_i\cdot\mathbf S_j ,
\label{eq:ham}
\end{equation}
where the sum runs over the coupled pairs of spins and \(J_{ij}>0\) denotes antiferromagnetic exchange.
The models differ only in which pairs are coupled (\cref{fig:lattices}).
We also study the transverse-field Ising model (TFIM), which tests the method on a model without the spin-rotation symmetry of the Heisenberg models.
All lattices are periodic and contain $N$ spins, and we quote excitation energies in units of $J$ for the conventional form $\sum J_{ij}\,\mathbf S_i\cdot\mathbf S_j=H/4$ so that they can be compared directly with the literature. Times are in units of $1/J$ of $H$; for the Heisenberg models, $t=0.30$ is $1.2/J$ in the conventional form.

Given a variational ground state $\ket\psi$, we compute the correlation function of \cref{eq:intro-corr} with $\ket{\psi_0}$ replaced by $\ket\psi$,
\begin{equation}
C^{xx}_j(t)=
\frac{\bra{\psi}\hat O^x(t)\,\hat O^x_j\ket{\psi}}{\braket{\psi}{\psi}},
\qquad
\hat O^x(t)=\hat O^x_c(t),
\label{eq:corr}
\end{equation}
for a single source site $c$ and every site $j$, and likewise for $C^{zz}_j(t)$; we drop the superscript where a statement holds for both.
The important feature of \cref{eq:corr} is that the operator $\hat O(t)$ depends only on the Hamiltonian, whereas the state does not depend on time, and since the restricted Boltzmann machine (RBM) respects translational symmetry, the results do not depend on which site we pick for $c$.
A Fourier transform over the separation between $j$ and $c$ then gives the signal at momentum $\mathbf k$,
\begin{equation}
C(\mathbf k,t)=\sum_j e^{i\mathbf k\cdot(\mathbf r_j-\mathbf r_c)}\,C_j(t),
\label{eq:ft}
\end{equation}
and a further Fourier transform over time gives the dynamical structure factor $S(\mathbf k,\omega)$.
On a finite lattice with an exact ground state, this signal is a sum of sharp lines,
\begin{equation}
C(\mathbf k,t)=\sum_n w_n\,e^{-i\omega_nt},
\qquad w_n\ge0 ,
\label{eq:spec}
\end{equation}
where $\omega_n=E_n-E_0\ge0$ are the excitation energies and each weight $w_n$ measures how strongly the spin operator at momentum $\mathbf k$ connects the ground state to the excited state $n$.
The total weight $C(\mathbf k,0)$ is proportional to the equal-time structure factor $S(\mathbf k)$.

\subsection{Pauli propagation of the operator}
\label{sec:m-pp}
Pauli propagation, also called sparse Pauli dynamics~\cite{BegusicChan2025}, stores the evolving operator as a sum of Pauli strings~\cite{Rudolph2025,BegusicChan2025,shrikhande2026pauli,CAMPSPP},
\begin{equation}
\hat O(t)=\sum_Pc_P(t)\,P ,
\label{eq:paulisum}
\end{equation}
which initially consists of the single string $\hat O_c$.
We evolve the operator in time steps $\delta t$ using a second-order Trotter formula, in which each factor is a Pauli rotation $e^{i\phi Q}$ generated by a Pauli term $Q$ of the Hamiltonian.
Under conjugation by such a rotation, a string $P$ transforms as
\begin{equation}
e^{i\phi Q}P e^{-i\phi Q}
=
\begin{cases}
P, & [Q,P]=0,\\
\cos(2\phi)\,P+i\sin(2\phi)\,QP, & \{Q,P\}=0.
\end{cases}
\label{eq:rotation}
\end{equation}
When $Q$ and $P$ anticommute, the rotation therefore replaces one string by a sum of two, since $QP$ is again a Pauli string up to a phase.
The number of strings therefore grows rapidly, and to control this growth we discard, after each rotation, any string whose coefficient falls below a cutoff $\varepsilon$ or that acts on more than $w_{\max}$ sites.
We use $\delta t=0.05$ ($0.025$ for the TFIM), $\varepsilon\approx10^{-6}$, and $w_{\max}$ between $6$ and $10$ (\cref{tab:norm}). Besides this truncation, the finite time step adds an $\mathcal O(\delta t^2)$ Trotter error (\cref{sec:trotter}).

Because the rotations preserve the sum $\sum_P|c_P|^2$, which equals one at $t=0$, the amount by which this sum has fallen below one measures the weight that truncation has discarded.
Every operator used in this work retains at least $95\,\%$ of its weight throughout its fitting window and at least $98\,\%$ at $t=0.30$ (\cref{tab:norm}).
Since the discarded weight indicates when truncation is becoming important but does not bound the error of a particular correlator, we also repeat the calculation with a different $w_{\max}$ for several systems (\cref{app:truncation}).
Finally, because the propagated operator does not depend on the ground state, we compute and store it once for each Hamiltonian and then reuse it for every state (Sec.~S1).

\subsection{Neural-network ground state}
\label{sec:m-nqs}
A neural quantum state is a variational wavefunction in which a neural network, used here simply as a flexible function with many adjustable parameters, takes a spin configuration $\sigma=(\sigma_1,\dots,\sigma_N)$ with $\sigma_q=\pm1$ and returns its amplitude $\psi(\sigma)$~\cite{CarleoTroyer2017}.
These amplitudes play the role of the coefficients in a configuration-interaction expansion, with the difference that they are computed on demand and never stored.
We use a restricted Boltzmann machine (RBM), which is one of the simplest networks of this kind,
\begin{equation}
\psi(\sigma)=s_0(\sigma)\prod_{h=1}^{\alpha N}\cosh\!\Big(\sum_q\mathcal W_{hq}\,\sigma_q\Big),
\label{eq:rbm-main}
\end{equation}
with weights $\mathcal W_{hq}$ and $\alpha$ hidden units per spin. With complex weights the network returns a complex amplitude, so it learns the phase of each amplitude as well as its magnitude; the weights are real only where the signs are known exactly (the TFIM and two Marshall-sign states, \cref{sec:nqs}).

We reuse the same weights at every lattice position, as is done in a convolutional network, which makes the state exactly translation invariant for any values of the weights~\cite{CarleoTroyer2017}.
This property is what allows a single source site to give every momentum (\cref{sec:m-contract}).
For some states we additionally project onto the correct symmetry under lattice rotations and reflections (\cref{sec:pg}).

The sign structure enters through the factor $s_0(\sigma)=\pm1$, which carries prior knowledge of the signs of the amplitudes.
For the unfrustrated models, these signs are known exactly from the Marshall sign rule~\cite{Marshall1955}, and we simply build them in.
At $J_2/J_1=0.2$ and $0.3$, we keep the same rule as a starting point and allow complex weights to learn the corrections to it.
At $J_2/J_1=0.5$, where the rule no longer holds, we instead set $s_0=1$ and multiply the RBM by a pair-product factor~\cite{Nomura2017,NomuraImada2021}, which is a determinant built from pair amplitudes that is closely related to the antisymmetrized geminal power wavefunction of quantum chemistry and that can change sign freely.

We optimize the parameters by variational Monte Carlo using the minSR algorithm~\cite{ChenHeyl2024}, and for the Heisenberg models, we minimize the energy together with a penalty on the total spin $\langle S^2\rangle$, since the true ground state is a singlet.
Because a low energy does not by itself guarantee an accurate wavefunction, we monitor the energy, the energy variance, and $\langle S^2\rangle$ of every state during training and compare them with exact, QMC, or published variational values before the state is used; for the frustrated states at $J_2/J_1=0.5$, we repeat this check on fresh samples (\cref{app:nqs}).

\subsection{Monte Carlo contraction}
\label{sec:m-contract}
The expectation value in \cref{eq:corr} is a sum over $2^N$ spin configurations, which we evaluate by sampling.
For any operator $A$,
\begin{equation}
\frac{\bra\psi A\ket\psi}{\braket{\psi}{\psi}}
=\E_{\sigma\sim|\psi|^2}\!\left[\frac{\bra\sigma A\ket\psi}{\psi(\sigma)}\right],
\label{eq:mc}
\end{equation}
where the average is taken over configurations drawn with probability proportional to $|\psi(\sigma)|^2$~\cite{BeccaSorella2017}.
A Pauli string acts on a configuration in a particularly simple way, because its $X$ and $Y$ factors flip the spins on which they act while its $Y$ and $Z$ factors contribute a sign or a factor of $\pm i$.
We call the set of flipped sites the flip set $F$ of the string, and we write $\sigma\oplus F$ for the configuration obtained from $\sigma$ by flipping those spins, which is a bitwise exclusive-or.
Inserting \cref{eq:paulisum} into \cref{eq:mc} then gives, for the $x$ channel,
\begin{equation}
\begin{aligned}
C_j(t)&=\E_{\sigma\sim|\psi|^2}\big[K_j(\sigma)\big],\\
K_j(\sigma)&=\sum_P c_P(t)\,\varphi_P(\sigma)\,
\frac{\psi(\sigma\oplus F_P\oplus j)}{\psi(\sigma)} ,
\end{aligned}
\label{eq:est}
\end{equation}
where $\varphi_P(\sigma)$ is the sign or phase contributed by string $P$ and the additional flip at $j$ comes from $X_j$.
The $z$ channel has the same form without the additional flip (\cref{sec:contract}).
Only the configurations are sampled; the entire Pauli sum is evaluated within each sample.

\Cref{eq:est} is affordable because the amplitude ratio depends on a string only through its flip set, so all strings with the same flip set (i.e., those with identical symplectic $X$ strings) share a single ratio (\cref{fig:schematic} e-f).
The network therefore needs to be evaluated only once per flip group, not once per string, and the remaining work for each string amounts to a few bit operations.
For an RBM, the ratio itself is also inexpensive, because flipping $|F|$ spins changes the input of each hidden unit by only $|F|$ terms.
It consequently costs $\mathcal O(\alpha N|F|)$ operations, compared with the $\mathcal O(\alpha N^2)$ operations of a fresh evaluation, and in our calculations $|F|\le w_{\max}+1\le11$.

Its variance is bounded as well.
For the exact operator and a normalized state,
\begin{equation}
\Var_{|\psi|^2}\!\left[K_j\right]\le1-|C_j(t)|^2\le1 ,
\label{eq:varbound}
\end{equation}
as shown in \cref{sec:variance}.
This bound follows from the fact that $A=\hat O(t)\hat O_j$ is unitary, so that the average of $|K_j|^2$ is at most $\bra\psi A^\dagger A\ket\psi=1$.
The statistical error of $C_j(t)$ is therefore at most $1/\sqrt{N_{\rm eff}}$ for $N_{\rm eff}$ independent samples, and this bound depends neither on time, nor on the size of the lattice, nor on the number of Pauli strings.
A larger operator makes each sample more expensive, but not noisier.
The effect of truncation on the bound is discussed in \cref{sec:variance}.

Because the state is translation invariant, $C_j(t)$ depends only on the separation $\mathbf r_j-\mathbf r_c$.
A single pass over the flip groups gives $K_j$ for every site $j$ (\cref{sec:kernel}), and \cref{eq:ft} then yields $C(\mathbf k,t)$ at every momentum that the lattice allows, $\mathbf k=2\pi(n_x,n_y)/L$.
The configurations are drawn by Metropolis sampling, with fresh samples at every time step, and the error bars are obtained from a bootstrap over independent runs, in which the runs are resampled to determine how much the result varies (\cref{sec:stats}).
For the Heisenberg models, an exact singlet gives the same signal in every spin direction, so we compute both the $x$ and $z$ channels, use their difference as a check on the quality of the state, and report the average $C_{\rm iso}=(2C^{xx}+C^{zz})/3$ (\cref{eq:Ciso}); for the TFIM we use only $C^{zz}$.

\subsection{Excitation energies from short-time signals}
\label{sec:m-extract}
The growth of the operator limits us to short times, $t\le t_{\max}$, where $t_{\max}$ lies between $0.30$ and $0.50$.
A direct Fourier transform of such a short signal would have an energy resolution of about $\pi/t_{\max}$, which is $2.6\,J$ for $t_{\max}=0.30$ and is far too coarse to be useful.
We therefore take advantage of the known form of the exact signal, \cref{eq:spec}, and fit the data with a small number $r$ of undamped lines that have positive weights.
This fit follows Refs.~\cite{KemperYangGull2024,CAMPSPP}, and we refer to it as PSD-Prony (\cref{sec:psdprony}).
Over such a short window, a fit that allowed the lines to decay would trade frequency for width (Secs.~S2\,D and~S2\,E).

We use $r=2$ throughout, so that one line describes the lowest excitation while the other represents all of the weight above it.
A single line would instead report only a weighted average of the two.
We take the lowest stable line to be the excitation energy at each momentum, and we test every reported line against a shorter window, against $r=3$, and against a different fitting method, the matrix pencil~\cite{HuaSarkar1990} (Sec.~S2\,C and~\cref{sec:band-assignment}).
When a line fails these tests, we describe it as sampling-limited if its momentum carries little weight, and as window-limited if two lines of similar weight lie closer together than the resolution.
The method therefore identifies the dominant low-energy excitation at each momentum, but it does not reconstruct broad continua.
In addition to the fitted lines, we use one quantity that requires no fit, namely the first moment $\langle\omega\rangle_{\mathbf k}=\sum_nw_n\omega_n/\sum_nw_n$, which is obtained from the initial slope of the signal (\cref{eq:spectral-centroid}).
Since it is an average over the spectrum, the first moment is an upper bound on the lowest excitation energy that has weight at $\mathbf k$.

\section{Results and discussion}
\label{sec:res}

\begin{figure*}[t]
\centering
\includegraphics[width=\linewidth]{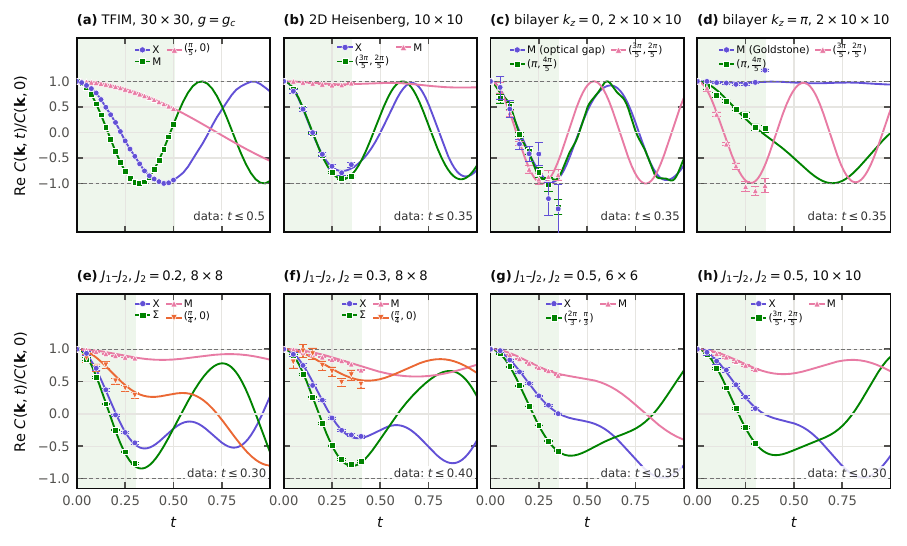}
\caption{The real-time signal ${\rm Re}\,C(\mathbf k,t)/C(\mathbf k,0)$, the spatial Fourier transform of the sampled correlations before any fit, shown at a few momenta for each lattice.
The points are PP-NQS data inside the fit window (shaded), with statistical error bars, and the lines are the two-line fits, which are continued to $t=1$ only to display the fitted frequencies.
(a)~TFIM on $30\times30$.
(b)~Square-lattice Heisenberg model on $10\times10$.
(c,\,d)~Heisenberg bilayer on $2\times10\times10$, in the channels that are symmetric ($k_z=0$) and antisymmetric ($k_z=\pi$) under exchange of the two layers.
(e,\,f)~$J_1$--$J_2$ model on $8\times8$ at $J_2/J_1=0.2$ and $0.3$.
(g,\,h)~$J_1$--$J_2$ model at $J_2/J_1=0.5$ on $6\times6$ and $10\times10$.
An exact signal cannot leave the band between the dashed lines, and the few late bilayer points in (c,\,d) that do so indicate the onset of truncation error (Sec.~S3\,B).}
\label{fig:corr-main}
\end{figure*}

\Cref{fig:corr-main} shows the real-time signal $C(\mathbf k,t)$, the Fourier transform of the sampled correlations before any fit.
In most panels, it completes less than one oscillation within the window, which is why we fit only two lines.
The comparisons with published values are collected in \cref{tab:compare}, and the complete results for every model, momentum, and lattice size are given in Secs.~S3 and~S4.
\subsection{Validation}
\label{sec:validation}

We validate PP-NQS in three complementary ways: against exact dynamics on 16-site lattices, against the exact spectrum of a frustrated 36-site lattice, and against the alternative of evolving the state.

On 16-site lattices, where both the ground state and its dynamics can be computed exactly, we train a state for each of the six model settings and compare PP-NQS with the exact time evolution of the exact ground state, analyzed with the same fit (\cref{fig:accuracy}, \cref{app:16sites}).
The median deviation of the excitation energies lies between $0.013$ and $0.033\,J$ for every model.
The accuracy is set more by the weight of a momentum than by the model or by the excitation energy: momenta with large weight are the most accurate, whereas momenta with little weight are noisier, as expected from a sampling error that scales as $S(\mathbf k)^{-1/2}$.

The frustrated $6\times6$ lattice at $J_2/J_1=0.5$ tests the real-time signal itself.
It is the most difficult case for which an exact spectrum has been published~\cite{FerrariBecca2018}, and from a digitized copy of that spectrum we reconstruct the exact signal $C(\mathbf k,t)$ and compare it with the PP-NQS data before any fit is performed (\cref{app:exact6}).
Over the window $t\le0.35$, the two signals differ by at most $0.055\,C(\mathbf k,0)$ at all nine momenta, and when both are fitted in the same way, the excitation energies agree to within $0.04\,J$ at the six momenta that carry most of the weight.

Finally, we compare PP-NQS with the TDVP evolution of an NQS on $4\times4$ lattices (\cref{app:tdvp4}).
The TDVP state drifts away from the exact one even without sampling noise, so the root-mean-square error of its correlators grows with time, to about $0.055$ at $J_2/J_1=0.5$ by $t=0.40$.
The PP-NQS error, in contrast, remains at its sampling level of $0.010$, because the state is fixed and the time-dependent approximations (truncation and the Trotter step) are confined to the operator.
On the $8\times8$ lattice with the same number of samples, TDVP also requires a much smaller time step and is several times more expensive over the windows used here (\cref{app:tdvp}).

A low energy alone does not certify a ground state.
On $8\times8$ lattices, for example, states that have a low energy but the wrong total spin place more than half of the weight at $\mathrm M$ at negative frequency, which is impossible for a true ground state (\cref{sec:res-accuracy}).
Weight at negative frequency is therefore a warning sign that costs nothing extra to compute.
A complete list of the sources of error, together with the test that controls each one, is given in \cref{tab:budget}.

\subsection{Sign-problem-free models}
\label{sec:res-sq}
\label{sec:res-other}

\begin{figure*}[t]
\centering
\includegraphics[width=\linewidth]{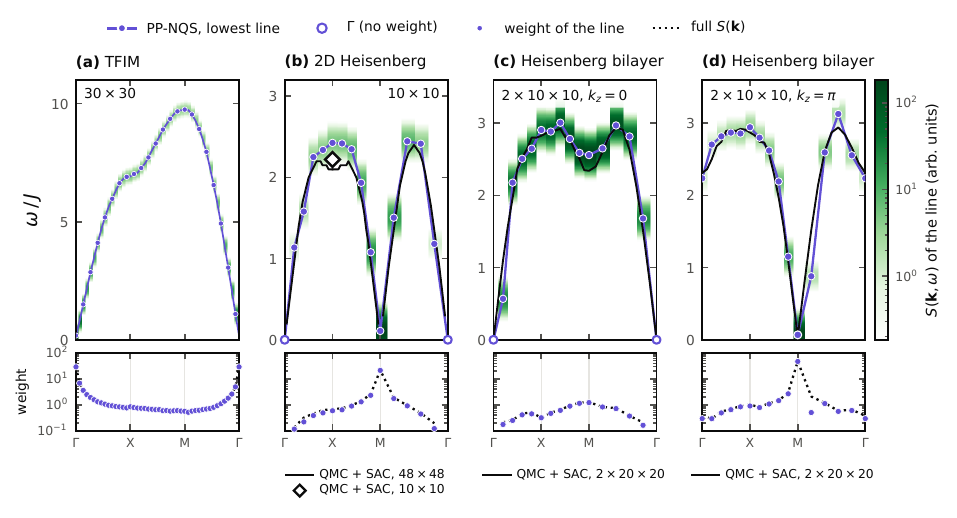}
\caption{Lowest excitation energy along the momentum path for the unfrustrated models.
(a)~TFIM on $30\times30$ at $g_c$.
(b)~Square-lattice Heisenberg model on $10\times10$.
(c,\,d)~Heisenberg bilayer on $2\times10\times10$ in the $k_z=0$ and $k_z=\pi$ channels.
The violet points are the PP-NQS excitation energies, and the open marker at $\Gamma$ indicates a momentum with zero weight that is not a fitted value.
The green background shows the weight of the plotted line on a logarithmic scale, and the strips below show this weight (points) together with the total weight $S(\mathbf k)$ (dotted).
The black symbols are QMC results, obtained with stochastic analytic continuation (SAC), on larger lattices, $48\times48$ in (b)~\cite{Shao2017} and $2\times20\times20$ in (c,\,d)~\cite{Lohofer2015}, while the open diamond in (b) is a QMC result on the same $10\times10$ lattice.}
\label{fig:bands-signfree}
\end{figure*}

\begin{figure*}[t]
\centering
\includegraphics[width=\linewidth]{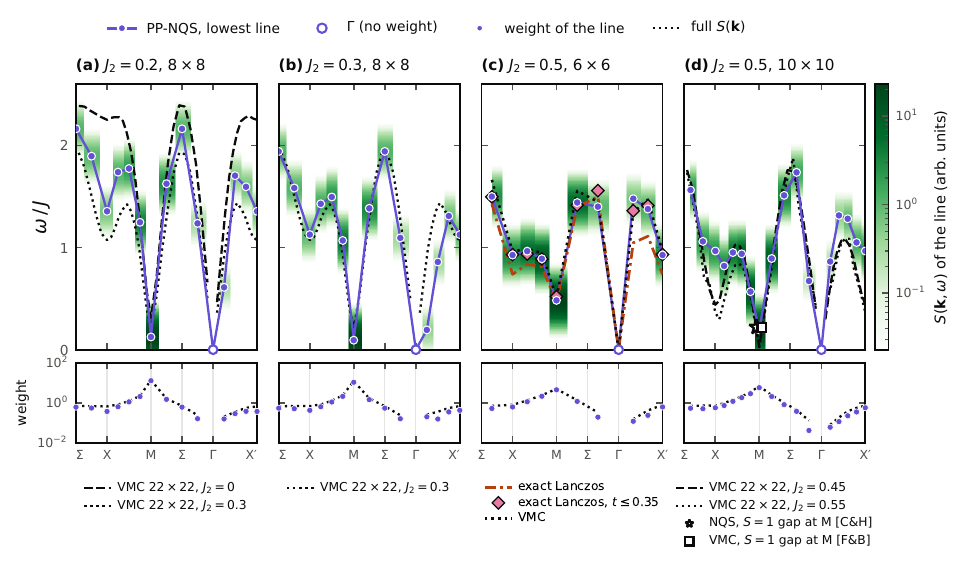}
\caption{Lowest excitation energy of the frustrated $J_1$--$J_2$ model.
(a)~$J_2/J_1=0.2$ and (b)~$0.3$ on $8\times8$. (c)~$J_2/J_1=0.5$ on $6\times6$ and (d)~on $10\times10$.
The symbols, background, and strips are the same as in \cref{fig:bands-signfree}.
In (c) the dash-dotted line is the exact spectrum of the same lattice and the dotted line is a variational calculation on the same lattice, both digitized from Ref.~\cite{FerrariBecca2018}, while the magenta diamonds are obtained by fitting the exact signal in the same way as the PP-NQS data.
In (a), (b), and (d) the dashed and dotted lines are variational results for a larger $22\times22$ lattice~\cite{FerrariBecca2018}, at $J_2/J_1=0$ and $0.3$ in (a), $0.3$ in (b), and $0.45$ and $0.55$ in (d), which are shown only as a guide to the shape.
In (d) the star and the square at $\mathrm M$ are published values of the gap on the same lattice~\cite{ChenHeyl2024,FerrariBecca2020}.}
\label{fig:bands-frustrated}
\end{figure*}

The transverse-field Ising model, the square-lattice Heisenberg model, and the Heisenberg bilayer have no sign problem, so their spectra can be compared with published results on lattices beyond the reach of exact methods: QMC for the two Heisenberg models and a time-evolved neural-network state for the TFIM (\cref{fig:bands-signfree}).

\subsubsection{Critical transverse-field Ising model}
The TFIM at its critical field has no spin-rotation symmetry, and its gap closes as the lattice grows.
Because its operator spreads slowly, we are able to reach lattices as large as $30\times30$, which contain $900$ spins (\cref{fig:bands-signfree}a).
On the $24\times24$ lattice, the gap at $\Gamma$ is $0.208(7)$, in agreement with the value of $0.212$ that was obtained by evolving a convolutional NQS with TDVP~\cite{MendesSantos2023}.
On the $30\times30$ lattice, the static structure factor of the trained state, $S^{zz}(\Gamma)=28.9(3)$, lies $9\,\%$ below the expected critical scaling (\cref{fig:fss}a), and the gap on that lattice is therefore likely to be overestimated (Sec.~S5).

\subsubsection{Square-lattice Heisenberg model}
In the ground state of this model, the spins form an entangled state with a checkerboard pattern of up and down spin-correlations, known as N\'eel order, whose strength is substantially reduced by quantum fluctuations~\cite{Sandvik1997}.
The elementary excitations are spin waves, also called magnons, which can be pictured as ripples of this pattern that carry a definite momentum.
The simplest spin-wave theory predicts the same magnon energy at $(\pi,0)$ and at $(\pi/2,\pi/2)$, but experiments on nearly ideal materials find a lower energy at $(\pi,0)$~\cite{Christensen2007}, and this dip is reproduced by series expansions and QMC~\cite{ZhengOitmaaHamer2005,SandvikSingh2001,Shao2017}.
Because the effect is a difference of only a few percent between two excitation energies, it is a demanding test of accuracy.

On the $10\times10$ lattice, the PP-NQS energies follow the shape of the QMC dispersion of a much larger lattice along the entire path (\cref{fig:bands-signfree}b), and the ground states themselves closely reproduce the magnetic order found by QMC (\cref{fig:fss}b).
On the $8\times8$ lattice, for which QMC results are available on the same lattice~\cite{SandvikSingh2001,Shao2017}, the PP-NQS energies at both momenta lie about $0.1\,J$ above the QMC values (\cref{tab:compare}), and extending the window does not change this difference (\cref{app:window}).
However, the two results are obtained in different ways: the QMC values are the lowest peaks of spectra obtained by analytic continuation of imaginary-time data, whereas PP-NQS gives the lower line of a two-line fit to a short real-time signal (Sec.~S3\,A).
Since the difference is nearly the same at both momenta, the dip between them can still be compared: the ratio $\omega(\pi,0)/\omega(\pi/2,\pi/2)$ is $0.935(7)$, in agreement with the values of $0.92$ to $0.93$ from QMC on the same lattice.
The dip is present at every lattice size from $6\times6$ to $10\times10$ (Sec.~S3\,A).
We also find less magnon weight at $(\pi,0)$ than at $(\pi/2,\pi/2)$, together with additional weight at higher energies, which is consistent with the neutron experiments~\cite{Christensen2007,DallaPiazza2015}, although a two-line fit over a short window cannot determine the nature of this higher-energy weight.

\subsubsection{Heisenberg bilayer}
\begin{figure*}[t]
\centering
\includegraphics[width=0.99\linewidth]{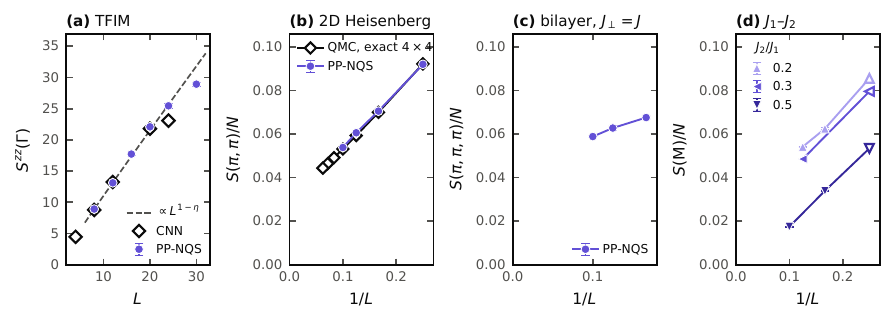}
\caption{Dependence of the equal-time structure factor on the linear lattice size $L$, which tests the quality of the ground states.
(a)~TFIM, $S^{zz}(\Gamma)$ plotted against $L$ for PP-NQS and for the neural-network states of Ref.~\cite{MendesSantos2023}, where the dashed line is the scaling expected at the critical point~\cite{Kos2016}.
(b)~Square-lattice Heisenberg model, $S(\pi,\pi)/N$ plotted against $1/L$ for PP-NQS and QMC~\cite{Sandvik1997}.
(c)~Heisenberg bilayer, $S(\pi,\pi,\pi)/N$ plotted against $1/L$, where $L$ is the linear size of each layer ($N=2L^2$); similar as single layer Heisenberg, the bilayer is two-dimensional, so the leading finite-size correction is linear in $1/L$.
(d)~$J_1$--$J_2$ model, $S(\mathrm M)/N$ plotted against $1/L$ for $J_2/J_1=0.2$, $0.3$, and $0.5$, where the open symbols are exact $4\times4$ values.
In (b)--(d), a value that remains finite as $1/L\to0$ signals checkerboard magnetic order.}
\label{fig:fss}
\end{figure*}

The Heisenberg bilayer couples two square lattices, and its operator spreads faster than in any of the other unfrustrated models studied here.
Its spectrum consists of two branches, one for each symmetry under exchange of the layers, and on the $2\times10\times10$ lattice of $200$ spins, PP-NQS resolves both of them (\cref{fig:bands-signfree}c,d). The staggered structure factor of the ground states, $S(\pi,\pi,\pi)/N$, extrapolates to a finite value as $1/L\to0$ (\cref{fig:fss}c), consistent with magnetic order at $J_\perp=J$.
Along the momentum path, the energies lie a median of $0.05\,J$ above the QMC results on the larger $2\times20\times20$ lattice~\cite{Lohofer2015}, which is comparable to the uncertainty of the QMC peak positions indicated in that work. The largest difference, for the line at $(\pi,\pi,0)$, contains contributions from both the short window and the difference in lattice size (Sec.~S4\,C).

\subsection{Frustrated \texorpdfstring{$J_1$--$J_2$}{J1-J2} model with a sign problem}
\label{sec:res-j1j2}

Adding a second coupling $J_2$ across the diagonals of the square lattice introduces frustration, because the checkerboard pattern that satisfies $J_1$ leaves every $J_2$ bond unsatisfied.
As $J_2$ increases, the checkerboard order weakens, and it disappears near $J_2/J_1\approx0.5$, where the checkerboard and striped classical states become degenerate and the nature of the ground state is still debated~\cite{Hu2013,FerrariBecca2018,FerrariBecca2020,NomuraImada2021}.
QMC has a sign problem for any $J_2>0$.
PP-NQS has no sign problem in the sampling, because configurations are drawn from $|\psi(\sigma)|^2$, which is never negative, and the signs of $\psi$ enter only through amplitude ratios that are evaluated exactly in each sample. The accuracy then depends on how well the variational state represents the signs, which we improve with a pair-product factor (\cref{sec:pp-factor}) and test against exact spectra.
As exact references, we use our own diagonalization of the $4\times4$ lattice and the published spectrum of the $6\times6$ lattice~\cite{FerrariBecca2018}.
Due to the lack of available reference calculations, we use the VMC spectra of a $22\times22$ lattice, computed with an excited-state ansatz of  Gutzwiller-projected particle--hole excitations~\cite{FerrariBecca2018}, only as a guide to the shape of the dispersion, since they are approximate and correspond to a different lattice size and $J_2$ values.

At moderate frustration, $J_2/J_1=0.2$ and $0.3$, the excitation energies on the $8\times8$ lattice change smoothly with $J_2$ (\cref{fig:bands-frustrated}a,b).
The clearest trend occurs at $\mathrm X=(\pi,0)$, where the energy decreases from $2.41(2)\,J$ at $J_2=0$ to $1.13(7)\,J$ at $J_2/J_1=0.3$.
At $J_2/J_1=0.3$ the energies at $\Sigma$ and $\mathrm X$ are also close to the $22\times22$ variational values.

At strong frustration, $J_2/J_1=0.5$, the pair-product factor is essential: it reduces the energy error of the $6\times6$ state by more than an order of magnitude (\cref{sec:pp-factor}).
With this state, the PP-NQS energies agree with the exact signal, fitted in the same way, to within $0.04\,J$ at the six momenta that carry most of the weight, and within the statistical errors at the three weak momenta near $\Gamma$ (\cref{fig:bands-frustrated}c).
At $\mathrm M$, for example, we obtain $0.48(1)\,J$, compared with the exact value of $0.47\,J$.
At $\mathrm X$, two exact levels lie closer together than the resolution of the window.
The fit returns a single line between them, and the exact signal fitted over the same window gives the same line.
This is the window-limited case of \cref{sec:m-extract}: the limitation arises from the window, not from PP-NQS.
The same lattice also allows a direct comparison with the variational excited-state calculation of Ref.~\cite{FerrariBecca2018} (dotted line in \cref{fig:bands-frustrated}c), which we discuss in \cref{sec:disc}.
On the $10\times10$ lattice at the same coupling, the variational state lies close in energy to the variational reference of Ref.~\cite{NomuraImada2021} and is close to a singlet.
Most of the weight at $\mathrm M=(\pi,\pi)$ lies in a single low-energy line. Over $t\le0.30$, the window least affected by truncation, this line lies at $0.19(4)\,J$ (\cref{fig:bands-frustrated}d), which agrees reasonably well with the gap to the lowest triplet state on the same lattice, $0.221(2)\,J$~\cite{ChenHeyl2024} and $0.216(3)\,J$~\cite{FerrariBecca2020}, both of which were obtained by optimizing the excited state directly.
The first moment at $\mathrm M$, $0.46(3)\,J$, which requires no fit, bounds this excitation from above.
The line softens from the $6\times6$ to the $10\times10$ lattice in the same way as the published gaps.
Together with the behavior of $S(\mathrm M)/N$, which decreases roughly linearly toward zero with $1/L$ (\cref{fig:fss}d), this softening is consistent with the absence of checkerboard order and with a gap at $\mathrm M$ that closes as the lattice grows.

This low-energy line is also the result most sensitive to truncation.
When we use longer windows, over which the operator has lost more of its weight, the fitted value decreases and eventually falls well below the published triplet gaps (to $0.09(5)\,J$ at $t\le0.40$), which a line with weight at $\mathrm M$ cannot do if those gaps are accurate.
Because a slow line that carries most of the weight is determined from small changes in a large signal, it is the first to be affected by the discarded strings.
A separate test on the $6\times6$ lattice supports this interpretation, since lowering the weight cap from $w_{\max}=10$ to $w_{\max}=8$ moves the line at $\mathrm M$ below the exact value.
For these reasons we report the result for $t\le0.30$, where the truncation is smallest (retained norm $99.4\,\%$, \cref{tab:norm}), rather than for the longer windows, which also retain more than $95\,\%$ of the norm; the values for all three windows are listed in Table~S4.
At $\mathrm X$ the $10\times10$ line is window-limited in the same way as on the $6\times6$ lattice, and it probably overestimates the lowest level, which published results for nearby lattice sizes place considerably lower~\cite{NomuraImada2021}.

\subsection{Comparison with other methods}
\label{sec:disc}

Variational Monte Carlo with an explicit ansatz for the excited states reaches larger lattices than we do here, namely $22\times22$ for the $J_1$--$J_2$ model~\cite{FerrariBecca2018}, but the two approaches make different approximations.
In that approach, both the ground state and the excited states are variational, so the excitation energies depend on the excited-state ansatz as well as on the ground state.
In PP-NQS only the ground state is variational, so that neither a model of the excited states nor a conversion from imaginary time is needed, and the output is the real-time signal itself, which can be tested point by point against exact dynamics.
On the $6\times6$ lattice at $J_2/J_1=0.5$, where the exact spectrum has been published, PP-NQS is the closer of the two at four of the six momenta with substantial weight and comparable at the other two (\cref{fig:bands-frustrated}c).
Our lattice sizes are currently limited by computing cost, not by a sign problem, and this cost grows only polynomially with the number of sites $N$.
At the times considered here, the propagated operator hardly depends on the lattice size, but the work required to join it with the state grows as $\alpha N^2$ per flip group (\cref{sec:kernel}), and keeping the statistical error of the weak momenta fixed requires a number of samples proportional to $N$ (Sec.~S6\,B).
Both the NQS optimization and operator evolution can be significantly sped up by using GPUs~\cite{NetKet3,ChenHeyl2024,Rende2024} and parallelized implementations (see Ref. \citenum{Rudolph2025}), respectively, but this is left for future work.

The TDVP evolution of an NQS, which evolves the state instead of the operator, accumulates error from one step to the next and depends on how the linear system is regularized~\cite{Hofmann2022,Sinibaldi2023}, whereas in PP-NQS the state is fixed and the time-dependent approximations (truncation and the Trotter step) are confined to the operator, where the truncation is monitored through the discarded weight.
On the $8\times8$ lattice, PP-NQS is also several times cheaper over the windows used here (\cref{sec:validation}), although this advantage decreases at later times, because the cost of PP-NQS grows with the size of the operator while the cost of a TDVP step remains roughly constant.

An MPS could also replace the NQS, since the propagated operator can be joined with any state that provides amplitude ratios or Pauli expectation values, and we have carried this out as well (\cref{app:mps}).
On the $8\times8$ periodic lattice, however, one sample from a MPS of bond dimension $2000$ costs about $2\times10^4$ times as much as one NQS sample for the same operator, because each amplitude ratio requires a contraction along the one-dimensional path of the MPS (\cref{sec:mps-sampled}).
An MPS also breaks two-dimensional translation symmetry, so its correlators would need an average over source sites.

\section{Conclusion}
\label{sec:conclusion}
In this paper, we have introduced PP-NQS, a method for computing the real-time spin correlations of two-dimensional quantum magnets.
The method assigns the time evolution to Pauli propagation of the operator, and it assigns the ground state to a neural quantum state that is trained once and never evolved.
The two are joined by a Monte Carlo average that uses only ratios of ground-state amplitudes, whose variance for the exact operator is at most one regardless of the number of Pauli strings, and from which a single propagated operator yields every momentum.
Pauli propagation can be used with any ground state that an NQS represents well, including frustrated ground states for which QMC has a sign problem.

We have shown that the method agrees with exact dynamics on 16-site lattices to within a few hundredths of $J$, and that it reproduces the zone-boundary dip of the square-lattice Heisenberg model, with $\omega(\pi,0)/\omega(\pi/2,\pi/2)=0.935(7)$ compared with $0.92$ to $0.93$ from QMC.
For the frustrated $J_1$--$J_2$ model, where QMC has a sign problem, it follows the exact $6\times6$ signal at $J_2/J_1=0.5$ to within a few percent, and on the $10\times10$ lattice, it finds a low-energy excitation at $(\pi,\pi)$ whose energy is consistent with the known triplet gap. 
Because the state is never evolved, the NQS error does not accumulate during the dynamics: on small $4\times4$ lattices, the TDVP evolution of an NQS drifts away from exact dynamics even without sampling noise, whereas PP-NQS stays at its sampling level. On the $8\times8$ lattice, PP-NQS is also several times cheaper than TDVP over the windows used here. Compared with an MPS, the NQS keeps the two-dimensional translation symmetry exactly, and on the $8\times8$ torus, one NQS sample costs about four orders of magnitude less than an MPS sample for the same operator.

However, the method currently has three main limitations. The first limitation is the accessible time window, set by the memory needed to store the growing Pauli expansion of the propagated operator (Sec.~S6\,B). This restricts us to the dominant low-energy line at each momentum. 
Second, momenta with small \(S(\mathbf k)\) have larger sampling errors, with relative error scaling as \(\sqrt{N/[N_sS(\mathbf k)]}\). Third, accuracy in the frustrated regime depends on the ground-state quality, which may be improved with a better suited ansatz but remains a challenge.

Because the errors of the state, the operator, and the sampling can be checked separately, each of them can be improved on its own; only the time window and the truncation compete, since both are set by the memory that stores the operator.
In particular, the stored operator depends only on the Hamiltonian, so it can be reused with improved ground states, such as those from deeper networks, without repeating the propagation.
Distributing the operator over several compute nodes would extend the time window and, with it, the energy resolution (Sec.~S1\,C).
Longer windows would in turn allow more than two lines to be fitted, which is the natural route from individual excitation energies toward full spectra.
We therefore expect PP-NQS to provide a route to the real-time spectra of frustrated two-dimensional magnets on lattices beyond the reach of exact methods.

\begin{acknowledgments}
N.J.M. acknowledges support by the National Science Foundation (Award No. 2622439).
A.F.K. acknowledges support by the U.S. Department of Energy, Office of Science, Office of Advanced Scientific Computing Research under Award Number DE-SC0025430.
We used the AI coding assistants Claude Code (Anthropic) and Codex (OpenAI) to help develop the simulation and analysis code, prepare figures, and draft parts of the manuscript.
The authors reviewed all AI-assisted code and results and are responsible for the final content.
\end{acknowledgments}

\section*{Data Availability}
The PP-NQS method is implemented in the Julia package PauliNQS.jl, which will be made publicly available upon publication.
The data supporting the findings of this article are available from the authors upon reasonable request.

\bibliographystyle{apsrev4-2}
\bibliography{references2}

\clearpage
\onecolumngrid
\appendix
\crefalias{section}{appendix}\crefalias{subsection}{subappendix}\crefalias{subsubsection}{subsubappendix}
\crefalias{table}{apptable}\crefalias{figure}{appfigure}
\let\addcontentsline\OrigAddContentsLine
\renewcommand{\tocname}{Appendix Contents}
\makeatletter\renewcommand{\l@subsection}[2]{}\renewcommand{\l@subsubsection}[2]{}\makeatother
\tableofcontents
\section{Neural-network ground states: ansatz and symmetries}
\label{sec:nqs}
This appendix constructs the variational ground state: the restricted Boltzmann machine and its amplitude ratios, its translation and point-group symmetries, and the pair-product factor used for the frustrated $J_1$--$J_2$ model.
In the appendices, $\psi$ denotes the full variational state, including the projection and the pair-product factor where they are used.
The parameters are optimized by variational Monte Carlo with minSR~\cite{ChenHeyl2024}. For the Heisenberg models, we minimize $\langle H\rangle+\lambda\langle S^2\rangle$ with $\lambda=4$, since the true ground state is a singlet; for the TFIM, we minimize $\langle H\rangle$ alone (Sec.~S7).

\subsection{Restricted Boltzmann machine}
The RBM~\cite{CarleoTroyer2017} couples $N$ visible spins $\sigma_q=\pm1$ to $M=\alpha N$ hidden spins $\eta_h=\pm1$ through a bipartite (``restricted'') network without hidden--hidden couplings.
Its Boltzmann weight is
\begin{equation}
\Phi(\sigma,\eta)=\exp\Big(\sum_qa_q\sigma_q+\sum_hb_h\eta_h+\sum_{h,q}\eta_h\mathcal W_{hq}\sigma_q\Big).
\end{equation}
Because each hidden spin enters linearly and independently of the others, the sum over the $2^M$ hidden configurations factorizes in terms of the hidden fields $\theta_h(\sigma)=b_h+\sum_q\mathcal W_{hq}\sigma_q$,
\begin{equation}
\begin{aligned}
\sum_{\{\eta\}}\Phi(\sigma,\eta)&=e^{\sum_qa_q\sigma_q}\prod_h\sum_{\eta_h=\pm1}e^{\eta_h\theta_h(\sigma)}\\
&=2^M\,e^{\sum_qa_q\sigma_q}\prod_h\cosh\theta_h(\sigma).
\end{aligned}
\end{equation}
Up to the constant $2^M$ and a fixed sign $s_0(\sigma)$, this gives the amplitude
\begin{equation}
\begin{aligned}
\pr(\sigma)&=s_0(\sigma)\,\exp\Big(\sum_q a_q\sigma_q\Big)\prod_{h=1}^{M}\cosh\theta_h(\sigma),\\
\theta_h(\sigma)&=b_h+\sum_q\mathcal W_{hq}\sigma_q .
\end{aligned}
\label{eq:rbm}
\end{equation}
The constant $2^M$ cancels in every normalized quantity, and the derivation holds unchanged for complex parameters.
In all production calculations, the biases are set to zero, $a_q=b_h=0$, and only the couplings $\mathcal W_{hq}$ of the RBM are optimized (\cref{sec:transl}). The couplings are real for the TFIM, whose $30\times30$ state also carries a fixed uniform two-body Jastrow factor, and complex for the Heisenberg models, except for two states that rely on the Marshall sign prior and use real couplings: the $6\times6$ square lattice and the $4\times4$ $J_2/J_1=0.2$ lattice, whose ground-state amplitudes are positive after removing the Marshall sign.
Writing $\pr/s_0=|\pr|e^{i\varphi}$, the phase of the network part is
\begin{equation}
\varphi(\sigma)=\sum_q\operatorname{Im}(a_q)\,\sigma_q+\sum_h\arg\cosh\theta_h(\sigma).
\end{equation}
For complex parameters, it is a configuration-dependent phase that is learned during the optimization.

The factor $s_0(\sigma)=(-1)^{N_\uparrow(A)}$, where $N_\uparrow(A)$ is the number of up spins on a chosen set of sites $A$, is an optional fixed sign prior, and $s_0=1$ when no prior is used. When $A$ is one sublattice of a bipartite lattice, $s_0$ is the Marshall sign~\cite{Marshall1955}, which is exact for the square lattice and the square bilayer.
For the $J_1$--$J_2$ model at $J_2/J_1=0.2$ and $0.3$, the Marshall sign is retained as a prior, and the complex RBM learns the remaining phase corrections.
At $J_2/J_1=0.5$, we set $s_0=1$, and the sign structure is learned by the complex RBM together with the pair-product factor (\cref{sec:pp-factor}). For the TFIM, the sign is simply $s_0=1$.

\subsubsection{Amplitude ratios}
Flipping the spins in a set $F$ shifts each hidden field, $\theta_h\to\theta_h+d_h$ with $d_h=-2\sum_{q\in F}\mathcal W_{hq}\sigma_q$. The amplitude ratio is therefore
\begin{equation}
\begin{aligned}
\frac{\pr(\sigma\oplus F)}{\pr(\sigma)}={}&\frac{s_0(\sigma\oplus F)}{s_0(\sigma)}\,e^{-2\sum_{q\in F}a_q\sigma_q}\\
&\times\prod_h\frac{\cosh(\theta_h+d_h)}{\cosh\theta_h},
\end{aligned}
\label{eq:ratio}
\end{equation}
which costs $\mathcal{O}(M|F|)$ operations when the fields $\theta_h(\sigma)$ are stored, compared with $\mathcal{O}(MN)$ for an evaluation from scratch. In the contraction, $|F|\le w_{\max}+1$, with $w_{\max}\le10$ here.
Every quantity computed in this work, namely the Metropolis acceptance, the local energy, $\langle S^2\rangle$ and the contraction, requires ratios of this form.
For the projected state, a ratio is a weighted sum of such RBM ratios over the $|G|$ images of $\sigma$, with weights from the stored log-amplitudes of these images (\cref{eq:pratio}), and the pair-product factor adds a determinant ratio (\cref{sec:pp-factor}). The normalization of $\psi$ is therefore never needed. Pauli strings with the same flip set share the same ratio, so the network is evaluated once per flip group and sample rather than once per string (\cref{sec:kernel}).

\paragraph{Ratios without transcendental functions:}
For the Heisenberg states, the hyperbolic functions in \cref{eq:ratio} can be avoided.
With $\rho_h=1/(1+e^{-2\theta_h})$,
\begin{equation}
\begin{aligned}
\frac{\cosh(\theta+d)}{\cosh\theta}&=\rho\,e^{d}+(1-\rho)\,e^{-d},\\
\tanh(\theta+d)&=\frac{\rho e^{d}-(1-\rho)e^{-d}}{\rho e^{d}+(1-\rho)e^{-d}},
\end{aligned}
\label{eq:rho}
\end{equation}
where $e^{\pm d_h}=\prod_{q\in F}e^{\mp2\mathcal W_{hq}\sigma_q}$ is assembled from tables of $e^{\pm2\mathcal W_{hq}}$ that are built once per parameter update.
A ratio then requires only a few complex multiply--add operations per hidden unit.
To avoid overflow, the products over $h$ are accumulated in blocks of $B$ hidden units with one logarithm per block, i.e.\ $\lceil M/B\rceil$ logarithms per ratio, the last block holding the remaining units.
Any $B$ for which a block product stays within the floating-point range gives the same ratio; we have used $B=64$. In the $x$-channel contraction, the additional flip of the target site $j$ uses
\begin{equation}
\frac{\cosh(\theta'_h-2\mathcal W_{hj}s)}{\cosh\theta'_h}=\cosh2\mathcal W_{hj}-s\tanh\theta'_h\,\sinh2\mathcal W_{hj},
\end{equation}
where $\theta'_h=\theta_h+d_h$ are the fields of $\sigma\oplus F$, $s$ is the spin at $j$ in $\sigma\oplus F$, and $\tanh\theta'_h$ is taken from \cref{eq:rho}.
This product over $h$ is formed directly from tables of $\cosh2\mathcal W_{hj}$ and $\sinh2\mathcal W_{hj}$, and it is recomputed from $\log\cosh$ in the rare case that it leaves the floating-point range.

\subsubsection{Translation symmetry by weight sharing}
\label{sec:transl}
A generic RBM has $\alpha N^2$ couplings and no lattice symmetry.
We instead use the translation-shared (convolutional) form of Ref.~\cite{CarleoTroyer2017}.
For a lattice with $m$ basis sites per unit cell, the network has $\alpha m$ filters $f_\ell$, and each hidden unit is labeled by a filter $\ell$ and a lattice translation $T$,
\begin{equation}
\mathcal W_{(\ell,T),q}=f_\ell(T^{-1}q),\qquad b_{(\ell,T)}=\beta_\ell,\qquad a_q=a_{\mathrm{basis}(q)} .
\end{equation}
Translations act on configurations as $(T\sigma)_{T(q)}=\sigma_q$.
If $s_0$ is translation invariant, this RBM is invariant under every lattice translation $T'$, $\pr(T'\sigma)=\pr(\sigma)$~\cite{CarleoTroyer2017}.
With $q'=T'^{-1}q$,
$\theta_{(\ell,T)}(T'\sigma)=\beta_\ell+\sum_qf_\ell(T^{-1}q)\,\sigma_{T'^{-1}q}=\beta_\ell+\sum_{q'}f_\ell\big((T'^{-1}T)^{-1}q'\big)\,\sigma_{q'}=\theta_{(\ell,T'^{-1}T)}(\sigma)$,
so a translation only permutes the hidden units of each filter, and the product over $h$ is unchanged.
The visible term is unchanged because $a_q$ depends only on the basis index of $q$.
The condition on $s_0$ holds for every $s_0$ used here, since in the sector $S^z_{\rm tot}=0$, a translation that exchanges the two sublattices changes the Marshall sign by $(-1)^{N/2}$, and $N/2$ is even for all lattices studied.
The state therefore carries exactly zero crystal momentum, with $\alpha mN$ independent couplings instead of $\alpha N^2$. Each hidden unit still couples to every site through a lattice-spanning filter, so the ansatz can support entanglement beyond an area law~\cite{DengLiDasSarma2017}.
Translation symmetry is not a property of a generic RBM.
Here it is imposed exactly by the parametrization and at no additional cost, because the number of hidden units remains $M=\alpha N$ and only their couplings are tied.
As a result, $\bra\psi A\ket\psi=\bra\psi TAT^{-1}\ket\psi$ for every operator $A$ and every lattice translation $T$, which is the property used in \cref{sec:m-contract}.

\subsubsection{Point-group projection}
\label{sec:pg}
The weight sharing fixes the crystal momentum but not how the state transforms under rotations and reflections.
We impose these quantum numbers by projecting onto a one-dimensional irreducible representation $\chi$ of the little group $G$. This constraint matters most on frustrated lattices, where an unconstrained optimization can converge to a low-energy state in the wrong symmetry sector.
For the projected states on the square, bilayer and $J_1$--$J_2$ lattices, $G$ is $C_{4v}$ about a site, with $|G|=8$.

Group elements act on configurations as $(g\sigma)_{g(q)}=\sigma_q$, and the projected state is
\begin{equation}
\psi_\chi(\sigma)=\frac{1}{|G|}\sum_{g\in G}\chi^{*}(g)\,\pr(g^{-1}\sigma).
\label{eq:m-proj}
\end{equation}
As for any projection onto a one-dimensional representation~\cite{Nomura2017,NomuraImada2021}, $\psi_\chi(h^{-1}\sigma)=\chi(h)\,\psi_\chi(\sigma)$ for every $h\in G$, that is, $U_h\ket{\psi_\chi}=\chi(h)\ket{\psi_\chi}$ for the unitary $U_h$ that implements $h$.
This follows from $\psi_\chi(h^{-1}\sigma)=|G|^{-1}\sum_g\chi^*(g)\,\pr\big((hg)^{-1}\sigma\big)$: with $g'=hg$ and $\chi^*(h^{-1}g')=\chi(h)\chi^*(g')$, the sum becomes $\chi(h)\,\psi_\chi(\sigma)$.
For every $g\in G$ and every lattice translation $T$, $g^{-1}Tg$ is again a translation, which acts trivially on $\pr$ (\cref{sec:transl}), so that $\psi_\chi(T^{-1}\sigma)=\psi_\chi(\sigma)$.
Together with translation invariance, $\psi_\chi$ therefore transforms according to a one-dimensional irreducible representation of the space group.
Numerically, we store $L_g=\log\pr(g^{-1}\sigma)+\log\chi^*(g)$ and evaluate
\begin{equation}
\begin{aligned}
\log\psi_\chi&=L_{\max}+\log\sum_ge^{L_g-L_{\max}}-\log|G|,\\
w_g(\sigma)&=\frac{\chi^*(g)\,\pr(g^{-1}\sigma)}{|G|\,\psi_\chi(\sigma)},\qquad\sum_gw_g=1 ,
\end{aligned}
\label{eq:wg}
\end{equation}
where $L_{\max}=\max_g\operatorname{Re}L_g$. Because $g^{-1}$ maps the configuration $\sigma\oplus F$ onto $g^{-1}\sigma\oplus g^{-1}(F)$, a ratio of the projected state is a weighted sum of ratios of the plain RBM,
\begin{equation}
\frac{\psi_\chi(\sigma\oplus F)}{\psi_\chi(\sigma)}=\sum_gw_g(\sigma)\,\frac{\pr\big(g^{-1}\sigma\oplus g^{-1}(F)\big)}{\pr(g^{-1}\sigma)} .
\label{eq:pratio}
\end{equation}
Each projected ratio therefore requires $|G|$ RBM ratios, and $|G|$ copies of the cached $\theta_h$ and $\rho_h$ are kept per configuration. This cost is partly offset in the contraction, where only one target site per orbit of the symmetries that fix the source is evaluated (\cref{sec:orbit}). Where translation symmetry alone already gives an accurate state, as for the TFIM and the $6\times6$ and $8\times8$ square lattices, we omit the projection.
All projected production states lie in the trivial representation $A_1$.
The representation is chosen before the optimization and kept fixed.

\subsubsection{RBM $\times$ pair product}
\label{sec:pp-factor}
For the $J_1$--$J_2$ model at $J_2/J_1=0.5$, the projected RBM alone does not reach an acceptable state.
On 6$\times$6, its training estimate ends $1.1\,\%$ above the exact energy, but the saved state, evaluated on fresh samples, lies $6.6\,\%$ above it (\cref{tab:app-ansatz} and~Sec.~S7).
Following Refs.~\cite{Nomura2017,NomuraImada2021}, we therefore multiply the RBM by a pair-product (Gutzwiller-projected BCS) factor,
\begin{equation}
\begin{aligned}
\psi(\sigma)&=\pr(\sigma)\,s(\sigma)\det\mathcal F(\sigma),\\
\mathcal F_{kl}&=f(R_k,r_l)=\phi\big[d(R_k,r_l)\big].
\end{aligned}
\label{eq:ppfactor}
\end{equation}
Here $R_1<\dots<R_n$ are the sites with spin up and $r_1<\dots<r_n$ those with spin down, with $n=N/2$.
The pair amplitude depends only on the displacement class $d$, which combines the cell displacement with the pair of basis sites, so that $\det\mathcal F$ is translation invariant.
The sign $s(\sigma)=(-1)^{\#\{i<j:\,\sigma_i=\downarrow,\,\sigma_j=\uparrow\}}$ is the fermion-ordering sign of $P_G\big(\sum f\,c^\dagger_\uparrow c^\dagger_\downarrow\big)^n\ket0$ in the spin basis.
The function $\phi$ has $N_cm^2$ complex parameters, where $N_c$ is the number of unit cells, and it is trained together with the RBM.
The point-group projection is applied to the product.
Our construction differs from that of Ref.~\cite{NomuraImada2021} in two respects.
In that work, $f$ is real, and several variants of the construction were used.
Here $\phi$ is complex and fully translation invariant, and the $C_{4v}$ projection is always applied. As the reference we take the lowest energy reported in Ref.~\cite{NomuraImada2021} for each lattice.

\paragraph{Initialization:}
The function $\phi$ is initialized with the d-wave pair amplitude
\begin{equation}
\phi(\mathbf r)=\frac1{N_c}\sum_{\mathbf k}\frac{\Delta_{\mathbf k}}{\varepsilon_{\mathbf k}+E_{\mathbf k}}\cos(\mathbf k\cdot\mathbf r),\qquad\Delta_{\mathbf k}=\Delta_0(\cos k_x-\cos k_y),
\end{equation}
where $\varepsilon_{\mathbf k}=-2(\cos k_x+\cos k_y)$, $E_{\mathbf k}=(\varepsilon_{\mathbf k}^2+\Delta_{\mathbf k}^2)^{1/2}$ and $\Delta_0=1$, evaluated at the minimum-image displacement.
The momentum grid is periodic in $x$ and antiperiodic in $y$, so that no $\mathbf k$ lies on the nodal lines and $v_{\mathbf k}/u_{\mathbf k}$ remains finite.
We add 5\,\% complex noise, because a real, lattice-symmetric $\phi$ makes $\mathcal F$ exactly singular on 32\,\% of the 4$\times$4 configurations.
The boundary condition affects only the initial state, since any $\phi$ indexed by displacement classes gives a translation-invariant factor.

\paragraph{Fast updates:}
For each configuration, we store $\mathcal F^{-1}$.
An exchange move, which swaps an up spin at $i$ with a down spin at $j$, replaces one row and one column of $\mathcal F$.
Two Sherman--Morrison steps then give the ratio and the new inverse in $\mathcal{O}(n^2)$ operations.
For a fixed configuration, the tables $\mathcal Q=f(\cdot,r)\mathcal F^{-1}$, $\mathcal P=\mathcal F^{-1}f(R,\cdot)$ and $\mathcal T=\mathcal Qf(R,\cdot)$ cost $\mathcal{O}(Nn^2+N^2n)$ and give every exchange ratio in $\mathcal{O}(1)$.
They are used for the local energy and $\langle S^2\rangle$.
The contraction requires a general $S^z$-conserving flip set, in which $a$ up spins are flipped down and $a$ down spins are flipped up.
The new matrix can then be written as $\mathcal F'=\mathcal F+UV^{\top}$, where $U$ and $V$ have $2a$ columns and collect the replaced rows and columns.
The matrix determinant lemma gives
\begin{equation}
\frac{\det\mathcal F'}{\det\mathcal F}=\det\big(I_{2a}+V^{\top}\mathcal F^{-1}U\big),
\label{eq:mdl}
\end{equation}
a $2a\times2a$ determinant that costs $\mathcal{O}(a^2n+a^3+N)$ with the tables.
The fermion sign is tracked exactly, and the ratios agree with direct determinants to $5\times10^{-13}$.
\paragraph{Sign structure:}
The RBM and pair-product factors represent the phase structure in different ways. In the RBM, the phase of $\pr(\sigma)$ is assembled from the contributions $\arg\cosh\theta_h(\sigma)$, each of which depends on a linear combination of the spins. By contrast, $s(\sigma)\det\mathcal F(\sigma)$ is the amplitude of a Gutzwiller-projected BCS state: a superposition of up--down pairings with amplitudes $f$, corresponding to singlet pairing when $f(x,y)=f(y,x)$. The determinant carries the fermionic exchange signs of this resonating-valence-bond superposition. Because no sublattice sign structure is imposed on $\phi$, the pair product does not enforce the Marshall sign rule.

We initialize $\phi$ from the projected d-wave BCS state used to describe the $J_1$--$J_2$ model near $J_2/J_1=0.5$~\cite{Hu2013}, and then optimize $\phi$ and the RBM jointly without a sign prior, setting $s_0=1$. On the $4\times4$ lattice, the exact ground state assigns $1.27\,\%$ of its probability weight to configurations whose sign violates the Marshall sign rule. The projected $\alpha=4$ RBM assigns only $0.33\,\%$ to these configurations. At the same $\alpha$, adding the pair product increases this weight to $1.48\,\%$. The optimized $\alpha=8$ pair-product state gives $1.14\,\%$, at a relative energy error of $+0.16\,\%$ (\cref{tab:app-ansatz,fig:app-marshall}). The physically relevant departure from the Marshall sign rule is therefore supplied by the pair product rather than by increasing the RBM width.
A factor-ablation test of the trained $\alpha=8$ state, in which the RBM is switched off after training, isolates the contributions of the two factors. Evaluated with the probability weights of the full state, the pair-product factor alone places $3.6\,\%$ of the weight on Marshall-violating configurations; with the RBM this drops to $1.14\,\%$, close to the exact $1.27\,\%$. The pair product thus supplies the sign structure, and the RBM corrects it.

\paragraph{Configurations near $\det\mathcal F=0$:}
The nodes of the d-wave pairing make intermediate quantities vanish, and three safeguards are needed.
The exchange ratio is evaluated without dividing by the intermediate Sherman--Morrison denominator.
The rank-one update of the inverse is replaced by a refactorization, which costs $\mathcal{O}(n^3)$ but is rarely required, whenever it would pass through a singular intermediate matrix.
Terms with an exactly singular $\mathcal F$, whose amplitude is zero, are recomputed rather than updated.
Constraining $f(x,y)=f(y,x)$, which makes the pair product an exact singlet, worsens the 4$\times$4 state with $\alpha=4$ from $+0.68\,\%$ to $+5.2\,\%$.
We therefore leave $f$ unconstrained and rely on the spin penalty $\lambda\langle S^2\rangle$ of the optimization to keep the product close to a singlet.
On 6$\times$6 at $J_2/J_1=0.5$, the resulting state is $+0.17\,\%$ above the exact energy, with $\langle S^2\rangle=0.003$.

\section{Production ground states: convergence and quality}
\label{app:nqs}
   
\begin{table*}[t]
\centering\small
\begin{tabular}{@{}l r l c c c c c@{}}
\toprule
state & $N$ & reference & $\Delta E/|E|$ & $\Var E/N$ & $V$ & $\langle S^2\rangle$ \\
\midrule
TFIM $30\times30$, $g=g_c$ & 900 & --  & -- & $4.0\times10^{-5}$ & $3.8\times10^{-6}$ & -- \\ 2D Heisenberg $10\times10$ & 100 & QMC \cite{Sandvik1997} & $+0.062\,\%$ &  0.048 & 0.0066 & 0.04 \\
Heisenberg bilayer $2\times8\times8$ & 128 & -- & --  & 0.115 & 0.012 & 0.09  \\
$J_1$--$J_2$ $6\times6$, $J_2/J_1=0.5$ & 36 & exact \cite{SchulzZimanPoilblanc1996} & $+0.162\,\%$ &  0.016 & 0.0039 & 0.003 \\
$J_1$--$J_2$ $10\times10$, $J_2/J_1=0.5$ & 100 & RBM+PP \cite{NomuraImada2021} & $+0.239\,\%$  & 0.034 & 0.0085 & 0.014 \\

\bottomrule
\end{tabular}
\caption{Ground-state quality, averages over the last 100 training iterations; the independent checks on fresh samples of the $J_2/J_1=0.5$ states are listed in \cref{tab:app-ansatz}. $\Delta E/|E|$: relative energy above the reference;
$V=N\Var E/E^2$: V-score \cite{Wu2024VarBench}; $\langle S^2\rangle$: total spin (0 for the exact singlet; not reported for the TFIM, which does not conserve the total spin). TFIM: averages over the last 100 iterations of the Jastrow stage; no reference energy exists at $30\times30$.}
\label{tab:app-nqs}
\end{table*}
The construction of the ground states is given in \cref{sec:nqs}. They are optimized by variational Monte Carlo~\cite{BeccaSorella2017} with the minSR form~\cite{ChenHeyl2024,Rende2024} of stochastic reconfiguration~\cite{Sorella1998}, and the training safeguards and the independent acceptance tests are described in Sec.~S7.
The sign-free states converge within 300--500 iterations and then improve slowly (the $10\times10$ square state ends $0.06\,\%$ above QMC, \cref{tab:app-nqs}); $\langle S^2\rangle$ settles at 0.02--0.10 up to 128 sites and at 0.19 for the $2\times10\times10$ bilayer, i.e.\ the states
are singlets up to a few percent of triplet weight. The 6$\times$6 $J_1$--$J_2$ state at $J_2/J_1=0.5$ (with the pair product) reaches
$0.17\,\%$ above the exact energy with $\langle S^2\rangle=0.003$.
The training curves of all production states and their V-scores are shown in Sec.~S7\,H.

On the $6\times6$ square lattice, separately trained projected RBMs with $\alpha=2$, 4, 8 and 16 lie $+0.075$, $+0.033$, $+0.019$ and $+0.009\,\%$ above the exact energy~\cite{SchulzZimanPoilblanc1996} (independent checks with 20000 samples), so the error falls steadily with the width of the network.
The 10$\times$10 state at $J_2/J_1=0.5$ ($\alpha=8$ $\times$ pair product, no Marshall prior) reaches $+0.239\,\%$ (\cref{tab:app-nqs}); an independent check with $10^5$ fresh samples gives $+0.240\,\%$ (robust estimates $+0.241$ and $+0.243\,\%$), $\langle S^2\rangle=0.019(2)$.
This is the state used for the $J_2/J_1=0.5$ band.

\paragraph{Ansatz, symmetry, and sign structure:}
\Cref{tab:app-ansatz} compares the ingredients of the variational states at $J_2/J_1=0.5$ on $4\times4$ and $6\times6$, where exact references are available, and on $10\times10$.
To examine the sign structure, we measure the overlap of the wavefunction phase with the Marshall sign,
\begin{equation}
\langle s\rangle_M=
\frac{\left|\sum_\sigma |\psi(\sigma)|\psi(\sigma)M(\sigma)\right|}
     {\sum_\sigma|\psi(\sigma)|^2},
\qquad
M(\sigma)=(-1)^{N_\uparrow^A}.
\label{eq:marshall-overlap}
\end{equation}
A value of one indicates exact agreement with the Marshall sign after removal of a global phase. On the $4\times4$ lattice at $J_2/J_1=0.5$, the exact ground state has $\langle s\rangle_M=0.9745$ and places $1.27\,\%$ of its probability weight on configurations whose sign is opposite to the Marshall sign. The $\alpha=8$ pair-product state, trained without a Marshall prior, reproduces both quantities closely: $\langle s\rangle_M=0.9771$ and a Marshall-violating weight of $1.14\,\%$. Its $6\times6$ counterpart gives $\langle s\rangle_M=0.979(1)$ and a violating weight of $1.05(5)\,\%$.
The $10\times10$ band state gives $\langle s\rangle_M=0.964(2)$ and a violating weight of $1.81(8)\,\%$, with the violating configurations spread evenly over the sample blocks.
By contrast, the projected $\alpha=4$ RBM assigns only $0.33\,\%$ of its weight to this sector and remains artificially close to the Marshall sign rule, with $\langle s\rangle_M=0.9933$. Although its energy is comparable, this state misses the line at $(\pi/2,0)$ by $0.45\,J$, whereas the pair-product state has a median line error of $0.015\,J$ (\cref{tab:4x4}). The relevant difference is therefore not apparent from the energy or $\langle S^2\rangle$ alone, but is visible in the fidelity and sign structure.

\begin{figure*}[t]
\centering
\includegraphics[width=0.9\linewidth]{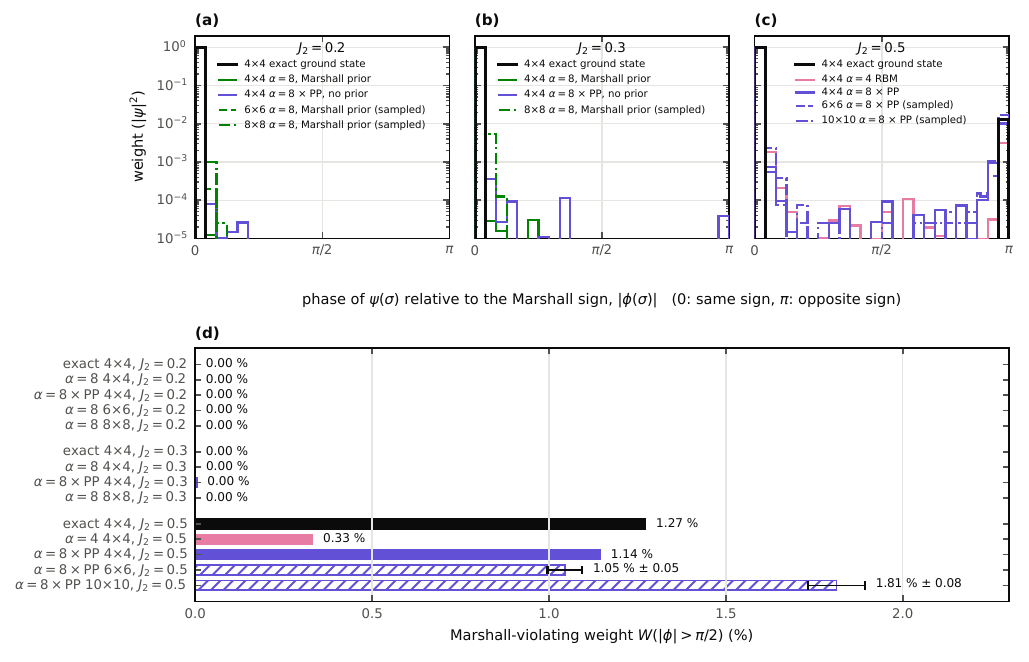}
\caption{Sign structure of the $J_1$--$J_2$ states relative to the Marshall sign $M(\sigma)=(-1)^{N_\uparrow^A}$. (a--c) Probability-weighted distributions of the phase difference $\phi(\sigma)=\arg\psi(\sigma)-\arg M(\sigma)$, after alignment of the global phase, at $J_2/J_1=0.2$, $0.3$, and $0.5$, respectively. The exact and variational $4\times4$ distributions are evaluated over the complete $S^z_{\mathrm{tot}}=0$ basis; the larger-lattice distributions are sampled from $|\psi|^2$. (d) Total probability weight for which $|\phi|>\pi/2$, corresponding to configurations whose sign is opposite to the Marshall sign. Hatched bars denote sampled results, with error bars obtained from 20 sample blocks. Values displayed as $0.00\,\%$ are below the plotting precision; no violating configurations were observed in the sampled weakly frustrated states.
A Marshall-sign ground state does not remove the QMC sign problem, which the $J_2$ terms of the Hamiltonian cause at every $J_2>0$.}
\label{fig:app-marshall}
\end{figure*}

The behavior at $J_2/J_1=0.2$ is qualitatively different. On the $4\times4$ lattice, the exact ground state has $\langle s\rangle_M=1.00000$ and no Marshall-violating configurations. An $\alpha=8$ state with the Marshall prior reproduces the exact state with fidelity $1.00000$. An independently trained $\alpha=8$ pair-product state without this prior also recovers essentially the same sign structure, with $\langle s\rangle_M=0.99998$ and fidelity 0.9990. For the sampled $6\times6$ band state, $\langle s\rangle_M=0.9999$, and no Marshall-violating configurations were observed among 40000 samples.
At $J_2/J_1=0.3$, the exact $4\times4$ state and the trained $4\times4$ and $8\times8$ states likewise show no resolved Marshall-violating weight (\cref{fig:app-marshall}).
Thus, on the lattices examined here, the ground-state sign remains consistent with the Marshall sign rule at $J_2/J_1=0.2$ and $0.3$, whereas at $J_2/J_1=0.5$ the physically relevant departure from that rule must be represented explicitly.

\begin{table*}[t]
\centering\small
\setlength{\tabcolsep}{4pt}
\begin{tabular}{@{}l l c c c c c@{}}
\toprule
lattice & ansatz (complex RBM, spin penalty $\lambda=4$) & $\Delta E/|E|$ & $\Var E/N$ & $\langle S^2\rangle$ & fidelity & $\langle s\rangle_M$ \\
\midrule
$J_1$--$J_2$ 4$\times$4, $J_2/J_1=0.5$ & $\alpha=8$, no projection & $+0.72\,\%$ & -- & -- & -- & -- \\
 & $\alpha=4$, C$_{4v}$ & $+0.284\,\%$ & 0.091 & 0.0069 & 0.9903 & 0.9933 \\
 & $\alpha=4$, C$_{4v}$ $\times$ pair product & $+0.683\,\%$ & 0.443 & 0.0357 & 0.9901 & 0.9694 \\
 & $\alpha=8$, C$_{4v}$ $\times$ pair product & $+0.157\,\%$ & 0.082 & 0.0037 & 0.9975 & 0.9771 \\
 & exact ground state & 0 & 0 & 0 & 1 & 0.9745 \\
\midrule
$J_1$--$J_2$ 6$\times$6, $J_2/J_1=0.5$ & $\alpha=8$, C$_{4v}$ & $+6.6\,\%$ (check) & 68 & -- & -- & -- \\
 & $\alpha=8$, C$_{4v}$ $\times$ pair product & $+0.170\,\%$ & 0.039 & 0.0030 & -- & 0.979(1) \\
\midrule
$J_1$--$J_2$ 10$\times$10, $J_2/J_1=0.5$ & $\alpha=8$, C$_{4v}$ $\times$ pair product & $+0.240\,\%$ & 0.060 & 0.019 & -- & 0.964(2) \\

\bottomrule
\end{tabular}
\caption{Ansatz, symmetry and sign structure of the $J_1$--$J_2$ states at $J_2/J_1=0.5$. 4$\times$4 $J_1$--$J_2$ rows with a variance:
exact evaluation on the full $2^{16}$ basis; other rows (and $\langle s\rangle_M$ on 6$\times$6, 40000 samples): independent sampled checks (6$\times$6 against \cite{SchulzZimanPoilblanc1996}, 10$\times$10 against \cite{NomuraImada2021}).
$\langle s\rangle_M$: overlap with the Marshall sign, defined in the text (1 for a state that obeys the Marshall sign rule). Pair products are trained without a Marshall prior. --: not evaluated.}
\label{tab:app-ansatz}
\end{table*}


\section{Contraction: estimator, variance and kernels}
\label{sec:contract}
This appendix gives the Monte Carlo estimator of \cref{eq:corr}, proves its variance bound, and describes the kernels that evaluate it for the plain, projected and pair-product states.

\subsection{The estimator}
Let $F$ be the set of sites on which a Pauli string $P$ contains $X$ or $Y$, and let $\mathcal Y$ and $\mathcal Z$ be its $Y$ and $Z$ sites. The string maps $\sigma$ to the single configuration $\sigma\oplus F$,
\begin{equation}
\bra\sigma P=(-i)^{|\mathcal Y|}\Big(\prod_{q\in\mathcal Y\cup\mathcal Z}\sigma_q\Big)\bra{\sigma\oplus F},
\label{eq:string-on-bra}
\end{equation}
and strings with the same flip set form a flip group, which shares one amplitude ratio $\psi(\sigma\oplus F)/\psi(\sigma)$.
Applying the local-estimator identity of \cref{eq:mc}~\cite{BeccaSorella2017} to $A_j=\hat O(t)\hat O_j$ gives
\begin{equation}
\begin{aligned}
C_j(t)&=\E_{\sigma\sim|\psi|^2}\big[K_j(\sigma)\big],\\
K_j(\sigma)&=\frac{\bra\sigma \hat O(t)\hat O_j\ket\psi}{\psi(\sigma)}=\sum_{P\in \hat O(t)}c_P\,\frac{\bra\sigma P\hat O_j\ket\psi}{\psi(\sigma)} .
\end{aligned}
\label{eq:K}
\end{equation}
Unlike other uses of a Pauli-propagated operator, only the configuration $\sigma$ is sampled, and all strings, with the signs and phases of their coefficients $c_P$, are summed exactly within each sample before the Monte Carlo average is taken.
Each string also requires only an amplitude ratio, not a tensor contraction.
By \cref{eq:string-on-bra}, $\bra\sigma P\hat O_j\ket\psi/\psi(\sigma)$ is a phase times a single amplitude ratio of the NQS, so neither a tensor network nor a matrix-product-operator (MPO) representation of $\hat O(t)$ is required. In the $x$ channel the ratio is $\psi(\sigma\oplus F\oplus j)/\psi(\sigma)$; in the $z$ channel the additional flip is replaced by the factor $(\sigma\oplus F)_j$, and the ratio is $\psi(\sigma\oplus F)/\psi(\sigma)$.

\subsection{Variance: a bound independent of time and of the number of strings}
\label{sec:variance}
For a normalized $\psi$ and any operator $A$, the local estimator $A_{\rm loc}(\sigma)=\bra\sigma A\ket\psi/\psi(\sigma)$ of \cref{eq:mc} satisfies the standard bound~\cite{BeccaSorella2017}
\begin{equation*}
\E|A_{\rm loc}|^2=\sum_{\sigma:\,\psi(\sigma)\ne0}|\psi(\sigma)|^2\,\frac{|\bra\sigma A\ket\psi|^2}{|\psi(\sigma)|^2}=\sum_{\sigma:\,\psi(\sigma)\ne0}|\bra\sigma A\ket\psi|^2\le\sum_\sigma|\bra\sigma A\ket\psi|^2=\bra\psi A^\dagger A\ket\psi,
\end{equation*}
with equality when no $\sigma$ with $\psi(\sigma)=0$ has $\bra\sigma A\ket\psi\ne0$, which we call the support condition.
For $A=\hat O(t)\hat O_j$ with the exact $\hat O(t)$, $A^\dagger A=\hat O_j\,e^{iHt}(\hat O_c)^2e^{-iHt}\,\hat O_j=1$, and with $\Var K_j=\E|K_j|^2-|C_j|^2$,
\begin{equation}
\Var_{|\psi|^2}\big[K_j\big]\le1-|C_j(t)|^2\le1\qquad\text{for every }t,\ j,\ N .
\label{eq:varK}
\end{equation}
The bound itself is standard; what is specific here is that $A=\hat O(t)\hat O_j$ is unitary up to truncation, so that the bound does not deteriorate with $t$.
Its consequence for the statistical error is stated in \cref{sec:m-contract}. The bound is modified by the support of the wavefunction, by the truncation of $\hat O(t)$, and by the transformation to momentum space:
\begin{itemize}
    \item \emph{Wavefunction support:}
In the $z$ channel, $Z_c(t)$ conserves $S^z_{\rm tot}$, so $Z_c(t)Z_j\psi$ remains in the $S^z_{\rm tot}=0$ sector in which $\psi$ is supported, and the bound is an equality.
In the $x$ channel, $X_c$ and $X_j$ each change $S^z_{\rm tot}$ by $\pm1$, so $\hat O(t)X_j\psi$ also has components with $S^z_{\rm tot}=\pm2$.
These components are never sampled, and the second moment is below 1.

\item \emph{Truncation:}
For the truncated operator $\hat O_{\rm tr}(t)$, the second moment is at most $\bra\psi\hat O_j\hat O_{\rm tr}(t)^\dagger\hat O_{\rm tr}(t)\hat O_j\ket\psi$, which remains close to 1 as long as the truncation is small.

\item \emph{Comparison with sampling strings:}
An alternative estimator samples the strings $P$ with probability $p_P=|c_P|/\|c\|_1$ and returns $\|c\|_1\,{\rm sgn}(c_P)\langle P\hat O_j\rangle$.
Its second moment is $\|c\|_1^2\sum_Pp_P|\langle P\hat O_j\rangle|^2\le\|c\|_1^2$.
This bound grows with the number of strings, since $\|c\|_1$ can reach the square root of the number of strings at fixed $\|c\|_2\le1$.
Summing the strings within $K_j$ avoids this growth.

\item \emph{Momentum resolution:}
The same argument applies to $K_{\mathbf k}=\sum_je^{i\mathbf k\cdot(\mathbf r_j-\mathbf r_c)}K_j$, the local estimator of $e^{-i\mathbf k\cdot\mathbf r_c}\hat O(t)\hat O_{\mathbf k}$ with $\hat O_{\mathbf k}=\sum_je^{i\mathbf k\cdot\mathbf r_j}\hat O_j$ as in \cref{eq:lines}.
For the exact $\hat O(t)$, it gives $\E|K_{\mathbf k}|^2\le\bra\psi\hat O^\dagger_{\mathbf k}\hat O_{\mathbf k}\ket\psi=N\,S(\mathbf k)$, while $C(\mathbf k,0)=S(\mathbf k)$ for a translation-invariant state.
The relative statistical error of $C(\mathbf k,t)/C(\mathbf k,0)$ is therefore at most $\sqrt{N/(N_{\mathrm{eff}}S(\mathbf k))}$, again independent of $t$.
This has two consequences.
First, at $\Gamma$ a singlet has $\hat O_{\Gamma}\ket\psi=2S^{x}_{\rm tot}\ket\psi=0$ (or $2S^z_{\rm tot}$), so $K_\Gamma(\sigma)=0$ in every sample, and a non-zero $C(\Gamma,t)$ measures spin contamination.
Second, the error is smallest where $S(\mathbf k)$ is large, near $(\pi,\pi)$ in N\'eel-ordered phases. These per-sample statements refer to $K_j$ evaluated at every site. With one site per orbit (\cref{sec:orbit}), as in the runs with projected states, the mean is unchanged, but the per-sample momentum estimator is no longer the local estimator of a single operator, so $K_\Gamma$ vanishes on average rather than in every sample.
\end{itemize}
\subsection{One string, all sites: the flip-group kernel}
\label{sec:kernel}
For the $xx$ channel and the plain RBM, \cref{eq:string-on-bra} gives
\begin{equation}
c_P\,\frac{\bra\sigma P\,X_j\ket\psi}{\psi(\sigma)}=\underbrace{c_P(-i)^{|\mathcal Y|}\prod_{q\in\mathcal Y\cup\mathcal Z}\sigma_q}_{p_P(\sigma)}\;
\frac{\psi(\sigma\oplus F\oplus j)}{\psi(\sigma)} ,
\end{equation}
where $\sigma\oplus F\oplus j$ denotes the configuration obtained by flipping the sites in $F$ and then site $j$, which is flipped back if $j\in F$.
Four observations make the sum over $P$ and $j$ inexpensive.
\begin{itemize}
    \item \emph{Grouping by flip set:}
The amplitude ratio depends on a string only through its flip set $F(P)$.
The strings are therefore grouped by $F$ once per time step.
For each sample, we first accumulate $A_F(\sigma)=\sum_{P:\,F(P)=F}p_P(\sigma)$, which costs $\mathcal{O}(|P|)$ bit operations per string, and then perform the ratio calculation once per group.
On the 8$\times$8 square lattice at $t=0.4$, the $1.95\times10^8$ strings fall into $9.4\times10^5$ groups, about 200 strings per group.

\item \emph{Selection by $S^z$:}
Because $\psi$ is supported in the sector $S^z_{\rm tot}=0$, the configuration $\sigma\oplus F\oplus j$ must lie in the same sector.
In the $xx$ channel, a group contributes only if $\sum_{q\in F}\sigma_q=\pm1$, and then only for the approximately $N/2$ sites $j$ that restore the balance.
In the $zz$ channel, where $\bra\sigma PZ_j\ket\psi$ involves no additional flip, only groups with $\sum_{q\in F}\sigma_q=0$ contribute, and the extra factor is the spin $(\sigma\oplus F)_j$ at site $j$ after the flips.

\item \emph{All sites in one pass:}
The shifted fields $\theta^F=\theta+d^F$ are formed once per group, at a cost of $\mathcal{O}(M|F|)$.
With $\sigma'=\sigma\oplus F$ and $d_{hj}=-2\mathcal W_{hj}\sigma'_j$, the additional flip at $j$ multiplies the ratio by $e^{-2a_j\sigma'_j}\prod_h\cosh(\theta^F_h+d_{hj})/\cosh\theta^F_h$, and by $-1$ if $j\in A$ when the sign prior $s_0$ is used.
Each factor equals $\cosh d_{hj}+\tanh\theta^F_h\sinh d_{hj}$, so that every site costs $\mathcal{O}(M)$ operations from the tables of $\cosh2\mathcal W$, $\sinh2\mathcal W$ and $\tanh\theta^F$.

\item \emph{Cost per sample:}
The cost per sample is
\begin{equation}
\begin{aligned}
\mathcal C_{\rm sample}&=\mathcal O\Big(\sum_{P\in\hat O(t)}|P|\Big)+\sum_{F\ \rm active}\mathcal O\big(M(|F|+n_j)\big),\\
n_j&\approx N/2\ (xx),\qquad n_j=1\ (zz),
\end{aligned}
\label{eq:cost}
\end{equation}
which is linear in the number of strings, with the RBM work amortized over each group.
For the $zz$ channel on 8$\times$8 at $t=0.4$, one time step with $10^4$ samples on 64 threads takes 4060\,s, which corresponds to about 130\,ns per string and sample on each thread.
\Cref{alg:contract} summarizes the contraction at one output time.
\end{itemize}
\begin{algorithm*}[t]
\noindent\rule{\linewidth}{0.8pt}\vspace{-8pt}
\caption{PP-NQS contraction at one output time $t$ ($x$ channel). For the $z$ channel the extra flip at $j$ is replaced by the factor $(\sigma\oplus F)_j$. Shown for the plain RBM; for projected states each ratio is the weighted sum of \cref{eq:pratio}, the pair product adds the determinant ratio of \cref{eq:mdl}, and only one representative site per orbit is evaluated (\cref{sec:orbit}).}
\label{alg:contract}
\vspace{-2pt}\noindent\rule{\linewidth}{0.4pt}
\begin{algorithmic}[1]
\Require $\hat O(t)=\sum_Pc_PP$ sorted once into flip groups $F$; RBM parameters $(a,b,\mathcal W)$; one site $j$ per orbit (\cref{sec:orbit})
\State draw $N_s$ configurations $\sigma\sim|\psi|^2$ \Comment{exchange moves, fresh at each $t$}
\For{each sample $\sigma$}
  \State $\theta_h\gets b_h+\sum_q\mathcal W_{hq}\sigma_q$ \Comment{once per sample}
  \State $K_j\gets0$ for all $j$
  \For{each flip group $F$ of $\hat O(t)$}
    \State $A_F\gets\sum_{P\in F}c_P\,(-i)^{|\mathcal Y_P|}\prod_{q\in\mathcal Y_P\cup\mathcal Z_P}\sigma_q$ \Comment{bit operations, no network call}
    \State $\theta'_h\gets\theta_h-2\sum_{q\in F}\mathcal W_{hq}\sigma_q$ \Comment{one update per group}
    \For{each site $j$ with $\sigma\oplus F\oplus j$ in the $S^z=0$ sector}
      \State $\theta''_h\gets\theta'_h-2\mathcal W_{hj}(\sigma\oplus F)_j$ \Comment{$\mathcal O(M)$}
      \State $K_j\gets K_j+A_F\,\psi(\sigma\oplus F\oplus j)/\psi(\sigma)$ \Comment{from $\theta''$ and $\theta$, \cref{eq:ratio,eq:pratio}}
    \EndFor
  \EndFor
\EndFor
\State $C_{cj}(t)\gets\frac1{N_s}\sum_\sigma K_j(\sigma)$; the other sites follow by symmetry
\State $C(\mathbf k,t)\gets\sum_je^{i\mathbf k\cdot(\mathbf r_j-\mathbf r_c)}C_{cj}(t)$
\end{algorithmic}
\vspace{2pt}\noindent\rule{\linewidth}{0.8pt}
\end{algorithm*}

\subsection{Projected states: one site per orbit}
\label{sec:orbit}
Inserting \cref{eq:m-proj} into \cref{eq:K} and relabeling the sites of every string by $q\to g^{-1}(q)$, with coefficients and phases unchanged, turns the $g$-term into the plain kernel on $g^{-1}\sigma$ at site $g^{-1}(j)$,
\begin{equation}
K^{\chi}_j(\sigma)=\sum_gw_g(\sigma)\,K^{\rm RBM}_{g^{-1}(j)}\big(g^{-1}\sigma;\,U_g^\dagger\hat O(t)U_g\big).
\label{eq:KP}
\end{equation}
If $\psi$ transforms according to a one-dimensional irreducible representation of $G$ and $H$ is $G$-invariant, then $C_j(t)=C_{h(j)}(t)$ for every $h$ in the stabilizer $G_c=\{h\in G:h(c)=c\}$ of the source site.
To see this, let $U_h$ implement $h$.
Then $U_hHU_h^\dagger=H$ and $U_h\hat O_cU_h^\dagger=\hat O_{h(c)}=\hat O_c$, so that $U_h\hat O(t)U_h^\dagger=\hat O(t)$, and $U_h\ket\psi=\chi(h)\ket\psi$ with $|\chi(h)|=1$.
Hence
$C_{h(j)}=\bra\psi\hat O(t)U_h\hat O_jU_h^\dagger\ket\psi=\bra\psi U_h\hat O(t)\hat O_jU_h^\dagger\ket\psi=|\chi(h)|^2\bra\psi\hat O(t)\hat O_j\ket\psi=C_j$.
The truncation rule treats all sites alike, so the truncation map commutes with $U_h$. It is applied after every Pauli rotation, however, and the Trotter term order (\cref{sec:trotter}) is not $G$-invariant, so for the propagated $\hat O(t)$ this equality holds up to the Trotter and truncation errors.
\Cref{eq:KP} is therefore evaluated only at one representative site per $G_c$-orbit, and the other sites of the orbit receive its value.
Since the point-group symmetrization averages over each orbit, this changes the symmetrized result only by the Trotter and truncation errors and the sampling noise.
For a site-centered group, $G_c=G=C_{4v}$, there are about $N/|G|$ representatives at large $N$ (15 on 8$\times$8 and 21 on 10$\times$10), so the $|G|$ terms of \cref{eq:KP} cost less than twice the $NM$ of the plain kernel per active group on 8$\times$8 and larger lattices.
The main extra cost of the projection is therefore the $|G|$ group-level updates of cost $\mathcal{O}(|G|M|F|)$.
At the representative sites, the result agrees with the generic evaluation per sample to $10^{-10}$, and on 6$\times$6 the contraction runs six times faster.

\paragraph{Pair product in the contraction:}
With the pair-product factor of \cref{eq:ppfactor}, each $g$-term multiplies the RBM ratio by the determinant ratio of \cref{eq:mdl} for the flips $g^{-1}(F)\oplus g^{-1}(j)$, reusing $\mathcal F^{-1}$ and the tables of $g^{-1}\sigma$.
For the $xx$ channel with $\varepsilon=10^{-6}$ and $w_{\max}=8$, the cost per sample on 6$\times$6 is 1.37 times that of the same contraction without the pair product (1.48 on 8$\times$8).
The pair-product contraction agrees with a brute-force evaluation on 4$\times$4 to $4.7\times10^{-14}$.

\subsection{Statistics}
\label{sec:stats}
Each array task uses independent chains and draws fresh samples at every time step, so that the noise is uncorrelated between time steps.
The tasks are pooled, and the errors of fitted frequencies are obtained by resampling over whole tasks.
In the bootstrap, each replica draws tasks with replacement and is refitted, which preserves the correlations between sites, channels and times within a task.
The jackknife over tasks is used as an alternative.
A parametric bootstrap with independent site errors would underestimate the error at large $S(\mathbf k)$, where the site errors are correlated through $K_{\mathbf k}$ (\cref{sec:variance}), whereas resampling over whole tasks retains these correlations.

\section{Spectral extraction}
\label{sec:extract}
This appendix describes how the momentum signals are formed and how the lowest line is extracted from a short time window. The derivation of the positive Toeplitz extension, the steps of the PSD-Prony fit, the other fitting methods, and the tests of the rank and of the method are given in Sec.~S2.

\subsection{Momentum signals}
For one source site $c$ and either channel, $C(\mathbf k,t)=\sum_je^{i\mathbf k\cdot(\mathbf r_j-\mathbf r_c)}C_{cj}(t)$.
For an exact ground state on a finite lattice, this signal is a sum of undamped lines,
\begin{equation}
C(\mathbf k,t)=\sum_nw_n\,e^{-i\omega_nt},\qquad w_n=\frac1N\big|\bra n\hat O_{\mathbf k}\ket{\psi_0}\big|^2\ge0 ,
\label{eq:lines}
\end{equation}
with $\hat O_{\mathbf k}=\sum_je^{i\mathbf k\cdot\mathbf r_j}\hat O_j$ and $\omega_n=E_n-E_0\ge0$, so that $S(\mathbf k,\omega)=\sum_nw_n\,\delta(\omega-\omega_n)$ is the dynamical structure factor that enters the inelastic neutron-scattering cross section~\cite{Squires2012}.
The non-negative weights at $\omega\ge0$ imply $C(\mathbf k,-t)=C(\mathbf k,t)^*$, and weight at negative frequency in a reconstructed spectrum flags an error of the ground state or of the extraction (\cref{sec:validation}).
On lattices with $m$ sites per unit cell, such as the bilayer ($m=2$), the physical structure factor is an average over the $m$ sources $s$ of a cell.
The space group maps $c$ to each $s$ by an operation $\pi_s$, so that $C_{sj}=C_{c,\pi_s^{-1}(j)}$, and
\begin{equation}
C(\mathbf q,t)=\sum_jw_{\mathbf q j}\,C_{cj}(t),\qquad w_{\mathbf q j}=\frac1m\sum_se^{i\mathbf q\cdot(\mathbf r_{\pi_s(j)}-\mathbf r_s)} ,
\end{equation}
on the full site grid, with $\mathbf q$ extending beyond the Brillouin zone of the cell.
The weights $w_{\mathbf qj}$ are computed once per lattice from the stored symmetry operations.
For exact Heisenberg dynamics, $U(1)$ symmetry about the $z$ axis gives $C^{xx}=C^{yy}$ for a state with fixed $S^z_{\rm tot}$, and $C^{xx}=C^{zz}$ requires in addition full $SU(2)$ symmetry and a singlet ground state.
We compute the $x$ and $z$ channels, use their difference to diagnose spin contamination and the symmetry breaking of the Trotter step (\cref{sec:trotter}), and fit the isotropic average
\begin{equation}
C_{\rm iso}\approx\frac{2C^{xx}+C^{zz}}{3},
\label{eq:Ciso}
\end{equation}
in which $C^{yy}$ is replaced by $C^{xx}$ up to the Trotter error. The TFIM uses only $C^{zz}$.
$\Gamma$ is excluded, since $C(\Gamma,t)=0$ for a singlet.
Each signal is also averaged over the images of $\mathbf k$ under the point group.

\subsection{PSD-Prony}
\label{sec:psdprony}
The lines are extracted with PSD-Prony~\cite{KemperYangGull2024,CAMPSPP}.
For an exact ground state, the Hermitian Toeplitz matrix $T_{mm'}=C(\mathbf k,(m-m')\delta t)$ of the signal is positive semidefinite (\cref{eq:lines}), and a positive-semidefinite Toeplitz matrix of rank $r$ smaller than its dimension decomposes uniquely into $r$ undamped lines with positive weights~\cite{Caratheodory1911,Toeplitz1911,Pisarenko1973}, which also defines the signal beyond the measured window.
For each momentum, we remove the small violations of positivity caused by the approximate state, the truncation and the sampling by alternating projections onto the positive-semidefinite and the Toeplitz matrices, keeping $T_{00}=S(\mathbf k)$.
We then obtain $r$ frequencies from the $r$ leading eigenvectors by ESPRIT~\cite{RoyKailath1989}, place them on the unit circle, and fit non-negative weights whose sum is $S(\mathbf k)$.
We use $r=2$ (\cref{sec:band-assignment}). As cross-checks we use rank 3, the symmetric matrix pencil~\cite{HuaSarkar1990}, which applies no positivity constraint, and filter diagonalization~\cite{MandelshtamTaylor1997} (Sec.~S2\,C).

\subsection{Band assignment and resolution criteria}
\label{sec:band-assignment}

\paragraph{Rank dependence:}
A rank-1 model represents the positive-frequency spectrum by a single
effective pole. The initial phase evolution is governed by the first
spectral moment,
\begin{equation}
\overline{\omega}(\mathbf k)
=
\frac{\sum_n w_n\omega_n}{\sum_n w_n}
=
i\,\frac{\partial_t C(\mathbf k,t)|_{t=0}}
        {C(\mathbf k,0)}.
\label{eq:spectral-centroid}
\end{equation}
The rank-1 frequency therefore follows a spectral average rather than
necessarily the lowest excitation. In our calculations, it lies between
the low-energy magnon and the spectral weight above it, arising from either
a continuum or another band. For an exact ground state all $w_n\ge0$ and $\omega_n\ge0$, so the first moment is an upper bound on the lowest line that carries weight at $\mathbf k$, and hence on the lowest excitation at $\mathbf k$.
In the $10\times10$ lattice at $J_2/J_1=0.5$ the initial slope of ${\rm Im}\,C(\mathrm M,t)$ gives $\overline{\omega}(\mathrm M)=0.46(3)\,J$, an upper bound up to the error of the variational state.

Rank 2 is the lowest rank that can separate these contributions. The
low-energy pole is stable when the rank is increased from 2 to 3 and agrees
with the available exact-spectrum benchmarks where one line carries most of the weight, whereas rank 1 retains the
expected upward shift toward the spectral average. We select the lowest
rank-2 pole satisfying
\begin{equation}
\omega_\ell>0.05J,
\qquad
\frac{a_\ell}{\sum_m a_m}\ge0.2.
\label{eq:band-selection}
\end{equation}
The second pole need not represent one physical excitation: on a finite lattice it can summarize several higher lines that develop into a continuum with increasing system size~\cite{Shao2017,Powalski2015,DallaPiazza2015}. Near-zero poles with at least $20\,\%$ of the weight are reported as soft modes.

\paragraph{Square-lattice reference:}
In the frequency convention used here, after converting excitation
energies from Pauli units by a factor of $1/4$, a uniformly renormalized
linear-spin-wave reference is
\begin{equation}
\omega_{\mathrm{rLSWT}}(\mathbf k)
=2Z_{\rm sw}J\sqrt{1-\gamma_{\mathbf k}^{\,2}},
\qquad
\gamma_{\mathbf k}
=\frac{\cos k_x+\cos k_y}{2},
\label{eq:rlswt}
\end{equation}
with the spin-wave renormalization factor $Z_{\rm sw}\simeq1.18$ \cite{Singh1989}. This approximation gives the same
energy at $(\pi,0)$ and $(\pi/2,\pi/2)$. Series expansions, QMC, and neutron
scattering instead find the magnon at $(\pi,0)$ to be approximately
$7$--$12\,\%$ lower (series $9\,\%$, QMC $10$--$12\,\%$, neutron scattering $7(1)\,\%$; \cref{tab:compare})
\cite{ZhengOitmaaHamer2005,SandvikSingh2001,Christensen2007,DallaPiazza2015}.
This zone-boundary reduction provides a sensitive test of the extraction.
At the ordering wavevector $\mathrm M=(\pi,\pi)$, the lowest finite-lattice triplet
belongs to the Anderson tower of states and has an energy that vanishes as
$1/N$ \cite{Anderson1952,Bernu1992}. It is a finite-size precursor of
spontaneous symmetry breaking rather than an ordinary point on the
dispersive magnon branch. We therefore display this line but do not use it
as an estimate of the thermodynamic magnon energy.

\paragraph{Extraction protocol:}
For every system, we apply the following procedure:

\begin{enumerate}
\item We use \(t_{\max}=0.30\)--\(0.40\) (\(0.5\) for the TFIM), inside which every operator retains \(\sum_P |c_P(t)|^2\ge0.95\); the window used for each lattice is listed in \cref{sec:res-protocol}.

\item We fit $C_{\mathrm{iso}}(\mathbf k,t)$ with rank-2 PSD-Prony and
compare the result with a shorter window ($t_{\max}=0.25$; $0.30$ and $0.35$ for $t\le0.40$), a rank-3 fit,
and the symmetric matrix pencil.

\item We obtain statistical uncertainties by bootstrapping the independent
contraction tasks. A momentum is retained when
\begin{equation}
S(\mathbf k)>3\sigma_{S(\mathbf k)},
\qquad
S(\mathbf k)>0.01\max_{\mathbf q}S(\mathbf q).
\label{eq:momentum-selection}
\end{equation}

\end{enumerate}

Increasing the number of independent samples reduces the statistical
uncertainty and stabilizes the fitted poles. In our convergence tests,
however, extending $t_{\max}$ produces a substantially clearer separation
of nearby frequencies than increasing the sample count at fixed
$t_{\max}$. The finite time window therefore remains the principal
limitation when two spectral components are close. Higher-energy lines are not reported. Momenta whose extracted poles change under the window, rank, or matrix-pencil checks are reported as window-limited when two lines lie within $\pi/t_{\max}$, and as sampling-limited when $S(\mathbf k)$ is small.


\subsection{Workflow and fitting windows}
\label{sec:res-protocol}
\label{sec:res-truncation}
\label{sec:res-extraction}

Unless stated otherwise, all spectra are obtained with the same three-step workflow (\cref{sec:m-extract}): we prepare and check the ground state, propagate $\hat O(t)$, and fit the momentum signals.
The ground state is an RBM with the appropriate lattice symmetries. Only for the $J_1$--$J_2$ model at $J_2/J_1=0.5$ is it multiplied by a pair-product factor.
Before a state is used for dynamics, its energy, energy variance and, where applicable, $\langle S^2\rangle$ are compared with an exact, QMC, or established variational reference, using averages over the last 100 training iterations and, for the states at $J_2/J_1=0.5$, an independent check on fresh samples (\cref{app:nqs}).

$\hat O(t)$ is propagated with a coefficient cutoff $\varepsilon$ and a Pauli-weight cap $w_{\max}$ (\cref{tab:norm}), and the retained norm is monitored at every step.
For the Heisenberg models, the two channels are combined into $C_{\mathrm{iso}}$ (\cref{eq:Ciso}), while the TFIM uses only $C^{zz}$.
Each momentum is fit using rank-2 PSD-Prony over a window \(t\le t_{\max}\) with \(t_{\max}=0.30\)--\(0.50\), inside which every operator retains at least \(95\,\%\) of its norm (\cref{tab:norm}). We use \(t\le0.30\) unless stated otherwise. The exceptions are \(t\le0.35\) for the \(6\times6\) and \(10\times10\) square-lattice Heisenberg model, the \(2\times8\times8\) and \(2\times10\times10\) bilayers (retained norm about \(96\,\%\)) and the \(6\times6\) lattice at \(J_2/J_1=0.5\), \(t\le0.40\) for \(8\times8\) at \(J_2/J_1=0.3\) (\(96.4\,\%\)), and \(t\le0.5\) for the TFIM.
Each line is checked against a shorter window, rank 3 and the symmetric matrix pencil, with errors from a bootstrap over tasks (\cref{sec:band-assignment}); $\Gamma$, where $S(\mathbf k)=0$ for a singlet, is not fitted.

\Cref{fig:corr-main} shows the time signals behind the fits, \cref{fig:bands-signfree,fig:bands-frustrated} summarize the resulting bands, and \cref{tab:compare,fig:fss} compare them with available references and examine their size dependence. Complete line values, spectra, full-zone maps, and finite-size data are given system by system in Sec.~S3.

In our study, rank-2 PSD-Prony, rank 3 and the symmetric matrix pencil agree wherever the low-energy line carries most of the weight.
A rank-1 fit, which over a short window approximates the weight-averaged frequency of the low-energy line and the higher-energy spectral weight, lies higher, by a median of $0.12$--$0.27\,J$ on the $J_1$--$J_2$ lattices of Table~S1, whereas allowing damped poles lowers the frequency by $0.4$--$0.9\,J$, because damping and frequency cannot be separated reliably over the short window
(Secs.~S2\,D and~S2\,E).
Sampling-limited momenta are reported with their bootstrap errors; for window-limited momenta, the spread of the extraction methods is included in the uncertainty.

\subsection{Time window and the operator norm}
\label{app:window}
\begin{figure*}[t]
\centering
\includegraphics[width=0.9\linewidth]{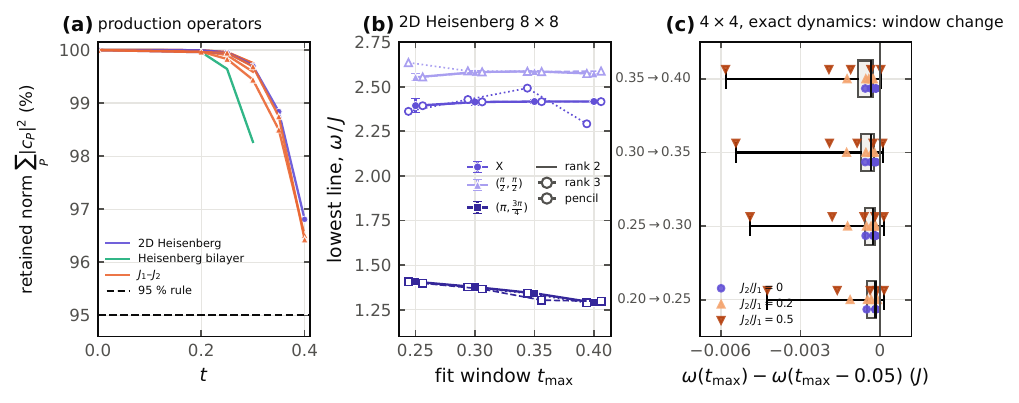}
\caption{Window sensitivity and the norm rule. (a) Retained Hilbert--Schmidt norm of the production operators (\cref{eq:norm}), $x$ channel; markers: operators followed to $t=0.40$ ($10\times10$ square and $J_2/J_1=0.5$, $8\times8$ at $J_2/J_1=0.3$); dashed: the 95\,\% acceptance threshold. (b) Square Heisenberg 8$\times$8, PP-NQS: lowest line at X,
$(\pi/2,\pi/2)$ and $(\pi,3\pi/4)$ against the fit window $t_{\max}$, for PSD-Prony rank 2 (filled, bootstrap errors over tasks),
rank 3 (open, dotted) and the symmetric matrix pencil (open, dashed). (c) The window alone: exact time evolution of the exact
4$\times$4 ground state at $J_2=0$, 0.2 and 0.5 (no truncation, no sampling); change of the rank-2 line between successive windows,
$\omega(t_{\max})-\omega(t_{\max}-0.05)$, for the five momenta of the irreducible wedge at each coupling; box: quartiles, whiskers: full range,
markers: momenta.}

\label{fig:app-window}
\end{figure*}

A line should depend on the fitting window only when unresolved spectral weight lies within $\pi/t_{\max}$ of it. The window test therefore probes how isolated each line is.
The windows used for each system are listed in \cref{sec:res-protocol}. All satisfy the 95\,\% norm rule (\cref{tab:norm}, \cref{fig:app-window}a), and each fit is checked against a shorter window.
Across systems, the median rank-2 line shift between the two windows is 0.02--0.08\,$J$, with a signed median within 0.08\,$J$ of zero. Rank 1 shifts less, but estimates the centroid.
On the $10\times10$ square lattice, the X estimate changes within its errors, 2.47(5), 2.42(5) and 2.39(4)\,$J$ at $t\le0.30$, 0.35 and 0.40. We use $t\le0.35$, where the operator retains 98.8\,\% of its norm (96.8\,\% at $t=0.40$).
The $6\times6$ operator at $J_2/J_1=0.5$, fitted to $t\le0.35$, retains 98.5$\%$ at $t=0.35$.

\paragraph{Window scan, square 8$\times$8:} The PP-NQS signals extend to $t=0.40$, allowing the window, extraction method, and errors to be checked at four window lengths (\cref{fig:app-window}b).
Over the 12 momenta of the path, the median change of the rank-2 line between successive windows is at most 0.03\,$J$, and after $t\le0.30$ no momentum moves by more than 0.06\,$J$.
X and $(\pi/2,\pi/2)$ are converged to about 0.01\,$J$ from $t\le0.30$ on, while $(\pi,3\pi/4)$ and $(0,\pi/2)$ still drift downward by less than 0.1\,$J$ up to $t\le0.40$.
The only large change is at $(\pi/4,\pi/4)$, a low-weight momentum near $\Gamma$ ($S(\mathbf k)=0.26$), which rises by 0.19\,$J$ from $t\le0.25$ to $t\le0.30$ and is stable afterwards.
Rank 3 and the pencil stay within 0.01\,$J$ of rank 2 (median) at $t\le0.30$ and $t\le0.40$.
The median bootstrap error falls from 0.020\,$J$ at $t\le0.25$ to 0.004\,$J$ at $t\le0.40$, the gain from a longer record that motivates the longest verified window.

The $t=0.35$ and 0.40 points are shown only as window-sensitivity tests. The shifts between windows on $8\times8$, 0.01--0.03\,$J$, are larger than the effect of the window alone on $4\times4$ (below), because the denser spectrum of the larger lattice places several lines within $\pi/t_{\max}$, and because sampling noise and operator truncation also change with the window.
For the other systems, the shifts between $t\le0.25$ and $t\le0.30$ lie within the bootstrap errors; the largest spread is for the $J_1$--$J_2$ model at $J_2/J_1=0.2$, where several momenta carry two lines.

\paragraph{Window dependence on $4\times4$:}
On $4\times4$, the exact ground state and its exact dynamics are available through $t=0.40$, so the window can be tested without sampling noise or operator truncation (\cref{fig:app-window}c).
We fit the five momenta of the irreducible wedge at $J_2/J_1=0$, 0.2 and 0.5.
Lengthening the window by 0.05 changes the rank-2 line by a median of $3\times10^{-4}\,J$ and by at most $0.006\,J$. Almost all of these shifts are downward, so the line approaches the exact Lanczos line from above.
At every window the median rank-2 line lies within $0.01\,J$ of the exact Lanczos line, whereas the median rank-1 error falls only from $0.09\,J$ at $t\le0.20$ to $0.04\,J$ at $t\le0.40$.
A line that is stable in the window is not always the lowest line, however. At $(0,\pi/2)$ for $J_2/J_1=0.5$, the lowest line carries only 31\,\% of $S(\mathbf k)$, and the window cannot separate it from the higher levels that carry the rest, so the rank-2 line lies 0.30--0.32\,$J$ above it at every window.


\section{Comparison with time-dependent NQS and MPS}
\label{sec:compare}

This appendix compares PP-NQS with time-dependent variational principle-NQS (TDVP-NQS), which evolves the NQS approximated state with standard TDVP based methods. From the same ground state, with the same time step and number of samples, PP-NQS is more accurate than TDVP on $4\times4$, where the TDVP error grows with time and its lines lie two to three times farther from the exact fit (\cref{app:tdvp4}).
TDVP also needs a step ten times smaller than the production PP-NQS step, and on $8\times8$ it costs 6--10 times more through $t=0.30$, a gap that narrows to 2--5 by $t=0.40$ as the PP-NQS cost grows with the Pauli expansion (\cref{app:tdvp}), while TDVP loses fidelity at the same time.
An MPS represents the $4\times4$ ground state exactly, but on the $8\times8$ torus its one-dimensional path preserves translation symmetry only approximately, and one MPS sample costs about $2\times10^4$ NQS samples (\cref{app:mps}).
Evolving the excitation itself with an MPS, by time-evolving block decimation (TEBD) or the TDVP~\cite{Vidal2004,WhiteFeiguin2004,Haegeman2016}, adds entanglement to an already large bond dimension~\cite{Verresen2018}.

\subsection{TDVP-NQS against PP-NQS on 4$\times$4}
\label{app:tdvp4}
As noted in \cref{sec:intro}, the errors of time-dependent VMC can accumulate during the evolution, whereas PP-NQS keeps the state fixed.
We compare the two methods on $4\times4$ lattices at $J_2/J_1=0$ and $0.5$, where exact dynamics is available. Both calculations start from the same stored ground state, a $C_{4v}$-projected complex RBM with $\alpha=4$ trained once with NetKet. Its fidelity with the exact ground state is $0.99999$ at $J_2/J_1=0$ and $0.9966$ at $J_2/J_1=0.5$. The sampled calculations use the same time step, $\delta t=0.005$, and the same sampling budget: four independent runs of 2000 samples per output time, with uncertainties obtained by resampling the four runs. Both methods are also evaluated by exact summation over all configurations. The reference is the exact evolution of the locally excited exact ground state,
\begin{equation}
\ket{\psi_{\rm exact}(t)}
=
e^{-iHt}Z_c\ket{\psi_{\rm exact}}.
\end{equation}
TDVP-NQS follows the standard time-dependent VMC construction~\cite{SchmittHeyl2020,MendesSantos2023}. NetKet~\cite{NetKet3} is used for this baseline to prepare the common ground state and integrate the TDVP equations. PP-NQS uses PauliNQS.jl and evaluates the same NetKet ground state. Evolving the locally excited state
$\ket{\psi(t)}=e^{-iHt}Z_c\ket{\psi_0}$ gives every real-space correlator through
\begin{equation}
C^{zz}_j(t)
=
e^{iE_0t}
\langle Z_j\psi_0\vert\psi(t)\rangle,
\end{equation}
where $E_0$ is the variational ground-state energy. The evolving network is
\begin{equation}
\log\psi_\theta(\sigma)
=
\log\psi_0(\sigma)
+
\sum_i a_i\sigma_i
+
\log\psi_{\rm RBM}(\sigma).
\label{eq:tdvp-ansatz}
\end{equation}
Here $\psi_0$ is the stored symmetric ground state. The visible biases are initialized as
$a_i=i\pi\delta_{ic}/2$, so that $e^{a_c\sigma_c}=i\sigma_c$. In the absence of the auxiliary RBM, this factor would produce exactly $iZ_c\ket{\psi_0}$. The additional unconstrained RBM has density $\alpha_x=1$ and small random initial weights, placing the initial state close to $iZ_c\ket{\psi_0}$ while providing the freedom required to represent the translation-breaking excitation. All parameters are subsequently evolved.
Projecting the Schr\"odinger equation onto the tangent space of \cref{eq:tdvp-ansatz} gives
\begin{equation}
\begin{aligned}
&\sum_q S_{pq}\dot\theta_q=-iF_p,\qquad
S_{pq}=\langle O_p^*O_q\rangle-\langle O_p^*\rangle\langle O_q\rangle,\\
&F_p=\langle O_p^*E_{\rm loc}\rangle-\langle O_p^*\rangle\langle E_{\rm loc}\rangle.
\end{aligned}
\label{eq:tdvp}
\end{equation}
Here
$O_p(\sigma)=\partial_{\theta_p}\log\psi_\theta(\sigma)$ and
$E_{\rm loc}(\sigma)=\langle\sigma|H|\psi_\theta\rangle/\psi_\theta(\sigma)$.
The averages are evaluated either by Monte Carlo or by exact summation. We integrate \cref{eq:tdvp} using fixed-step fourth-order Runge--Kutta, which requires four solutions of the TDVP linear system per time step.

The quantum geometric tensor $S$ is ill-conditioned and must be regularized. We compare two NetKet drivers:

\begin{figure*}[t]
\centering
\includegraphics[width=\linewidth]{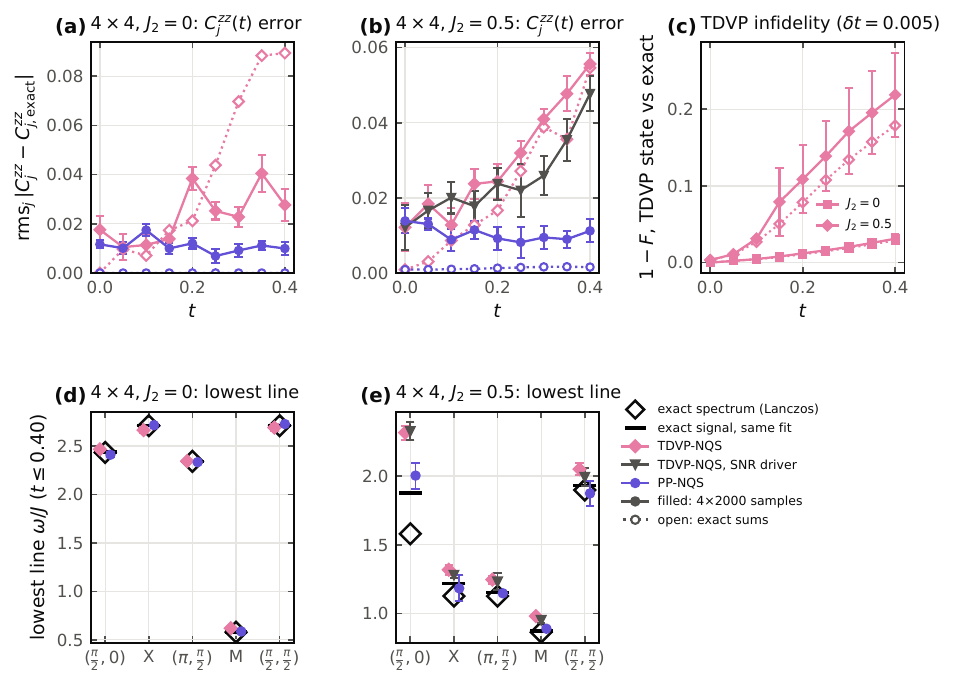}
\caption{TDVP-NQS and PP-NQS on $4\times4$, with the state, time step and sampling budget of \cref{app:tdvp4}; error bars from bootstrapping the four runs. (a,b) RMS error of $C^{zz}_j(t)$ relative to exact evolution at $J_2/J_1=0$ and $0.5$. Colors denote the method; filled symbols and solid lines show sampled calculations, and open symbols and dotted lines show exact sums. (c) Infidelity of the TDVP state relative to exact evolution (squares: $J_2/J_1=0$; diamonds: $J_2/J_1=0.5$). (d,e) Lowest rank-2 line extracted through $t\le0.40$. Open diamonds show the exact Lanczos energies, horizontal bars show the same fit applied to the exact signal, and the remaining symbols show the sampled methods (dark grey triangles: TDVP-NQS with the signal-to-noise-regularized driver). At \((\pi/2,0)\), even the rank-2 fit to the exact signal differs from the Lanczos energy, indicating that \(t\le0.40\) is too short to resolve this excitation on the 16-site lattice.
}
\label{fig:tdvp-vs-ppnqs}
\end{figure*}

\begin{itemize}
\item The standard driver, \texttt{TDVP}, applies the diagonal shift
$S\rightarrow S+10^{-4}\openone$ and uses a pseudoinverse with a smooth cutoff for small singular values.
\item The \texttt{TDVPSchmitt} driver implements the signal-to-noise regularization of Schmitt and Heyl~\cite{SchmittHeyl2020}. It diagonalizes $S$, estimates the signal-to-noise ratio of each component of $F$ in that basis, and suppresses components whose ratio is below one in addition to applying the singular-value cutoff.
\end{itemize}
Both drivers are provided by NetKet. The TDVP equations leave the global phase and normalization undetermined, so we write
$\psi=e^{c(t)}\psi_\theta$ and evolve the scalar
\begin{equation}
\dot c
=
-i\langle E_{\rm loc}\rangle
-
\sum_p\dot\theta_p\langle O_p\rangle.
\end{equation}
The correlator is then evaluated as
\begin{equation}
C^{zz}_j(t)
=
e^{iE_0t}e^{i\,{\rm Im}\,c(t)}
\frac{\langle Z_j\psi_0\vert\psi_\theta\rangle}
     {\|\psi_0\|\,\|\psi_\theta\|},
\end{equation}
with the normalization fixed by $C^{zz}_c(0)=1$. For configurations sampled from $|\psi_\theta|^2$, the overlap is estimated using
\begin{equation}
\frac{\mathbb E[\sigma_j e^d]}
     {\mathbb E[|e^d|^2]^{1/2}},
\qquad
d=\overline{\log\psi_0-\log\psi_\theta}.
\end{equation}
On $4\times4$, the overlap is also evaluated by exact summation.

For PP-NQS, $\hat O(t)$ is generated using the same second-order Trotter product and the same step $\delta t=0.005$. On $4\times4$, this product can be evaluated in the full $2^{16}$-dimensional space without truncating the Pauli expansion. The resulting error therefore contains the fixed ground-state and finite-step contributions and, in the sampled calculations, Monte Carlo noise, but no Pauli-string truncation.

\begin{itemize}
\item \emph{Time-step convergence:}
The TDVP integration step is determined from the exact-sum calculation (Fig.~S11). At $t=0.30$, the fidelity with exact evolution is $0.98$ for both $\delta t=0.005$ and $0.0025$, showing that $\delta t=0.005$ is converged with respect to the RK4 step. The corresponding fidelities at $\delta t=0.01$, $0.02$, $0.025$, and $0.05$ are $0.97$, $0.83$, $0.52$, and $0.15$. At the larger steps, most of the loss occurs during the first step and is accompanied by an abrupt change in the energy, which exact evolution conserves (Fig.~S11b).

TDVP therefore requires approximately ten times as many steps as the production PP-NQS propagation at $\delta t=0.05$, with four solutions of the geometric-tensor equations at every RK4 step. We did not test whether an adaptive integrator could reduce this cost. For PP-NQS, the step enters through the Trotter approximation. Without operator truncation, the correlators obtained at $\delta t=0.05$ and $0.005$ differ by an RMS of $0.002$--$0.003$ over the sites, below the sampling error of approximately $0.010$ obtained with 8000 samples.

\item \emph{Correlation functions and fidelity:}
\Cref{fig:tdvp-vs-ppnqs} compares both methods with exact dynamics. For PP-NQS, the RMS error of $C^{zz}_j(t)$ remains near its sampling level of $0.010$ throughout the evolution at both couplings. With exact sums, it remains below $3\times10^{-3}$, reflecting the fixed ground-state and residual finite-step errors. The TDVP error increases with time; in the sampled runs it reaches $0.02$--$0.04$ at $J_2/J_1=0$ and about $0.055$ at $J_2/J_1=0.5$ by $t=0.40$. Under exact summation, with the standard driver, it grows as well, to $0.09$ at $J_2/J_1=0$ and $0.055$ at $0.5$, so it is predominantly systematic.

The TDVP fidelity $F(t)=|\langle\psi_{\rm exact}(t)|\psi_{\rm TDVP}(t)\rangle|^2$, whose initial value contains the ground-state infidelity, decreases, with exact sums, from $0.99999$ to $0.981$ at $t=0.30$ and $0.971$ at $t=0.40$ for $J_2/J_1=0$, and from $0.9966$ to $0.866$ and $0.821$ at $J_2/J_1=0.5$.
The four sampled runs give $F=0.980(2)$ and $0.969(6)$ at $J_2/J_1=0$ and $0.83(6)$ and $0.78(6)$ at $J_2/J_1=0.5$, so the loss is predominantly systematic. In one of the four sampled runs at $J_2/J_1=0.5$, the standard driver becomes unstable between $t=0.10$ and $0.15$ and the regularized driver between $t=0.20$ and $0.25$, with energy changes of $26\,\%$ and $31\,\%$, and both reach only $F=0.64$--$0.70$ at $t=0.40$.

\item \emph{Extracted lines:}
Applying the same rank-2 extraction through $t\le0.40$, the median deviation from the same fit applied to the exact signal is $0.010\,J$ for PP-NQS and $0.029\,J$ for TDVP at $J_2/J_1=0$. At $J_2/J_1=0.5$, the corresponding deviations are $0.034\,J$ for PP-NQS, $0.11\,J$ for the standard TDVP driver, and $0.08\,J$ for the signal-to-noise-regularized driver. At matched ground state, time step, and sampling budget, PP-NQS therefore gives median line errors approximately two to three times smaller on these lattices. Its sampling contribution decreases as $N_s^{-1/2}$ toward a fixed ground-state and Trotter baseline, whereas TDVP additionally accumulates variational evolution error.
\end{itemize}

\subsection{Large-lattice comparison with TDVP-NQS}
\label{app:tdvp}
On the 8$\times$8 square Heisenberg torus, where exact dynamics is not available, we compare both methods with published QMC results.

\paragraph{Setup:}
Both calculations use the same variational ground state: a translation-symmetric complex RBM without point-group projection, with $\alpha=8$, 512 independent parameters, and the Marshall sign. Its energy is $E/N=-2.68959(26)$, $0.16\,\%$ above the QMC value. After exporting the state to NetKet, the two implementations of $\log\psi$ agree to $10^{-13}$ on the validation configurations. The comparison therefore uses the same initial state and isolates the subsequent treatment of the dynamics.
TDVP represents the locally excited state $Z_c\ket{\psi_0}$ by augmenting the ground-state RBM with an unconstrained RBM of density $\alpha_x=1$, giving 4736 parameters in total. The parameters are evolved with RK4 at $\delta t=0.005$, using 4096 samples per step, a diagonal shift of $10^{-4}$, and either the standard or signal-to-noise-regularized driver of \cref{app:tdvp4}. Each driver is run for three independent seeds through $t=0.40$, giving an aggregate sampling budget of $12288$ samples per time step. The seed-to-seed variation provides the TDVP uncertainty. Because TDVP measures only the $zz$ channel, we use the same channel for PP-NQS. The external references are QMC results for the $8\times8$ torus: the equal-time correlations of Sandvik~\cite{Sandvik1997} and the zone-boundary magnon energies of Sandvik and Singh~\cite{SandvikSingh2001}.

\begin{figure*}[t]
\centering
\includegraphics[width=0.85\linewidth]{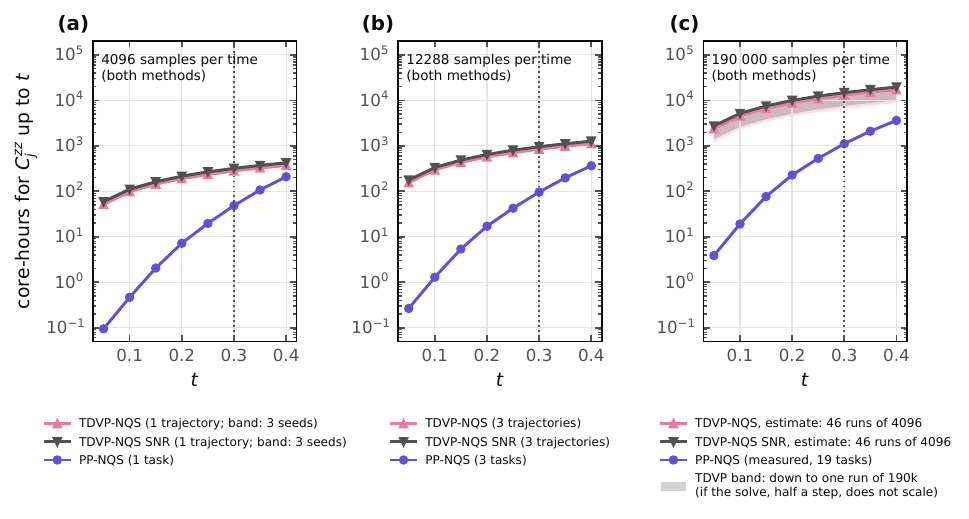}
\caption{Cost of $C^{zz}_j(t)$ on the 8$\times$8 torus, TDVP-NQS against PP-NQS from the same ground state: core-hours to time $t$ at equal numbers of samples per time.
(a) 4096 samples: one TDVP trajectory (band: three seeds) and one PP-NQS task.
(b) 12288 samples: three TDVP trajectories and three PP-NQS tasks of 4096 samples.
(c) 190000 samples: PP-NQS measured (19 tasks); TDVP estimated from the 4096-sample runs, as 46 independent trajectories (lines) down to one trajectory with 190000 samples per step if half of each step, the linear solve, does not grow with the number of samples (band).
TDVP: wall time on 64 cores.
PP-NQS: one propagation of $\hat O(t)$ (64 threads), string grouping per task and contraction per sample, from the production timings.
Dotted line: end of the production window, $t=0.30$.}
\label{fig:app-tdvp8-cost}
\end{figure*}

\paragraph{Time-step stability:}
Energy conservation provides an internal diagnostic of the TDVP evolution. At $\delta t=0.005$, the energy remains within $\pm0.3\,\%$ of its initial value in all six trajectories. At $\delta t=0.05$, the production Trotter step used by PP-NQS, the standard and regularized TDVP drivers change the energy by $-57\,\%$ and $-74\,\%$, respectively, after the first step, and by $-151\,\%$ and $-79\,\%$ at $t=0.40$. The same instability is observed on $4\times4$ (Fig.~S11).

\paragraph{Correlations and lines against QMC:}
PP-NQS reproduces the published equal-time correlations of this lattice~\cite{Sandvik1997} within its statistical errors, whereas individual TDVP trajectories deviate by as much as $18\,\%$. These deviations are already present at $t=0$ and therefore come from the finite-sample overlap estimator rather than from the evolution.
At $t\le0.30$, both methods place the two zone-boundary lines above the QMC magnon energies~\cite{SandvikSingh2001}. The offsets are $0.16(3)$ and $0.15(1)\,J$ for PP-NQS, $0.09(9)$ and $0.09(19)\,J$ for the standard TDVP driver, which is therefore statistically compatible with QMC, and $0.26(6)$ and $0.24(9)\,J$ for the regularized driver. The TDVP uncertainties are 2--20 times larger than those of PP-NQS, and the TDVP lines vary by as much as $0.5\,J$ between fitting windows; given the smaller TDVP sampling budget, the variation between seeds, and this window dependence, the agreement of the standard driver does not establish greater accuracy.
The full comparison is given in Sec.~S8\,B.

\paragraph{Computational cost:}
A TDVP trajectory requires 45--52 core-hours per interval $\Delta t=0.05$, corresponding to ten RK4 steps, and reaches $t=0.30$ in 4--5.5 hours on 64 cores (\cref{fig:app-tdvp8-cost}). PP-NQS incurs a one-time operator-propagation cost of 25 core-hours through $t=0.30$ and 131 core-hours through $t=0.40$. Its contraction cost follows the number of retained flip groups and grows rapidly with time: summed over all output times, it is 20 core-seconds per sample ($zz$) through $t=0.30$ and 64 core-seconds per sample through $t=0.40$.

At matched sample counts through $t=0.30$, TDVP requires 280 core-hours for 4096 samples and 841 core-hours for $12288$ samples; the corresponding regularized-driver costs are 318 and 955 core-hours. PP-NQS requires 49 and 97 core-hours, respectively. Extrapolating TDVP to the $190000$ samples used in the production PP-NQS calculation gives 6600--13000 core-hours for the standard driver and 7500--14800 core-hours for the regularized driver, compared with the measured PP-NQS cost of 1111 core-hours. The range reflects whether the sample-independent linear solve can be amortized within one larger trajectory or whether the calculation is divided among many trajectories.

A direct TDVP calculation with $190000$ samples would therefore require substantially more computational time than was available for the present comparison. We restrict the TDVP calculations to three trajectories of 4096 samples each and defer a benchmark at the full PP-NQS production sample count to future work. Accordingly, the unequal-sample results compare the statistical quality presently attained by the two calculations, while the efficiency comparison is based on the matched budgets of 4096 and $12288$ samples.
At matched sample counts, TDVP is approximately 6--10 times more expensive through $t=0.30$; the extrapolation to $190000$ samples gives a factor of approximately 6--13. By $t=0.40$, this ratio decreases to 2--5 because the incremental PP-NQS contraction cost grows with the Pauli expansion, whereas the TDVP cost per integration step remains approximately constant.

For the short-time signals used here, PP-NQS is therefore less expensive at a fixed sampling budget (\cref{fig:app-tdvp8-cost}). TDVP cost increases with both the sample count and the number of variational parameters. Because the local excitation breaks translation symmetry, its unconstrained parameter count grows with system size. By contrast, before the operator wraps around the periodic lattice, the number of Pauli-string groups in PP-NQS is controlled primarily by the operator light cone rather than by the total number of sites.

\subsection{MPS ground states and MPS contraction}
\label{sec:mps-sampled}
\paragraph{Ground-state preparation:}
For the square Heisenberg model, DMRG (ITensors with $U(1)$ symmetry~\cite{ITensor2022}) reaches a relative energy error of $7\times10^{-8}$ on 4$\times$4 at $D=256$, below that of the RBM ($2.4\times10^{-6}$).
On 6$\times$6, however, it remains at $8\times10^{-3}$ at $D=256$, higher than the RBM ($1.2\times10^{-3}$).
The bond dimension required at fixed accuracy grows rapidly with the width of the lattice, exponentially for an area-law state~\cite{StoudenmireWhite2012}.
For 8$\times$8, $D=2000$ reaches $+0.46\,\%$ above the QMC energy (\cref{app:mps}), the bond dimension also used for the reference state of Ref.~\cite{CAMPSPP}.
Configurations are drawn from these states by perfect sampling (described below).

\paragraph{Contraction through a matrix-product operator:}
An MPS can close Pauli propagation in two ways.
In the first, used in Ref.~\cite{CAMPSPP}, $\hat O(t)$ is converted into a matrix-product operator (MPO).
For the 8$\times$8 square lattice, Ref.~\cite{CAMPSPP} prepared a $D=2000$ DMRG reference state but contracted the operator with SVD-truncated copies of bond dimension 500--1200, because contracting with $D=2000$ was too expensive.
Because $\hat O(t)$ contains millions of strings, the resulting operator is large, so strings with coefficients below $1\times10^{-3}$ to $5\times10^{-3}$ were discarded before the contraction and the result was extrapolated in the discarded norm of the evolved operator.
In PP-NQS, by contrast, all strings of $\hat O(t)$ enter the contraction, for example all $1.95\times10^8$ strings of the 8$\times$8 operator with $\varepsilon=10^{-6}$ and $w_{\max}=8$.

\paragraph{Contraction with sampled MPS configurations:}
A second route draws configurations from the MPS and evaluates the estimator of \cref{eq:K} using MPS amplitude ratios. This avoids constructing a MPO, but makes each Monte Carlo sample considerably more expensive than for an NQS. The difference can be understood from the cost of a single amplitude ratio.

\begin{itemize}
\item \emph{Amplitudes and environments:}
Ordering the $N$ sites of the periodic lattice along a one-dimensional snake path, the amplitude of an MPS (an open chain of tensors; the periodic bonds of the lattice become long-range terms along the path) is
\begin{equation}
\psi(\sigma)
=
A^{[1]\sigma_1}A^{[2]\sigma_2}\cdots A^{[N]\sigma_N},
\qquad
A^{[k]\sigma_k}\in\mathbb C^{D_{k-1}\times D_k},
\quad D_k\le D .
\label{eq:mps}
\end{equation}
For a fixed configuration, define the left and right environments by
$L_k=L_{k-1}A^{[k]\sigma_k}$ and
$R_k=A^{[k]\sigma_k}R_{k+1}$, with $L_0=R_{N+1}=1$.
Each environment is a vector of dimension at most $D$, and constructing all environments costs $\mathcal{O}(ND^2)$. The amplitude can then be recovered at any bond as $\psi(\sigma)=L_kR_{k+1}$.

\item \emph{Perfect sampling:}
In right-canonical form,
$\sum_s A^{[k]s}A^{[k]s\,\dagger}=\openone$.
The conditional probability for the spin at site $k$ is therefore
\begin{equation}
p(\sigma_k\,|\,\sigma_1,\ldots,\sigma_{k-1})
=
\frac{\left\|L_{k-1}A^{[k]\sigma_k}\right\|^2}
     {\left\|L_{k-1}\right\|^2}.
\end{equation}
Sampling these conditional probabilities sequentially produces exact, independent configurations from $|\psi|^2$~\cite{FerrisVidal2012}, at a cost of $\mathcal{O}(NdD^2)$ per configuration, where $d=2$ for a spin-$\tfrac12$ system. Drawing configurations is not the dominant cost. The expensive step is evaluating the amplitude ratios required by every flip group of $\hat O(t)$.

\item \emph{One amplitude ratio:}
Let $F$ be a flip set whose first and last sites along the MPS path are $a$ and $b$. Using the stored environments,
\begin{equation}
\frac{\psi(\sigma\oplus F)}{\psi(\sigma)}
=
\frac{1}{\psi(\sigma)}
L_{a-1}
\left[
\prod_{k=a}^{b}
A^{[k]\,(\sigma\oplus F)_k}
\right]
R_{b+1}.
\label{eq:mps-ratio}
\end{equation}
Evaluating this expression requires propagating a vector through
$\ell=b-a+1$ matrices and therefore costs $\mathcal{O}(\ell D^2)$. In the $x$ channel, the additional flip at each target site $j$ is handled by constructing flipped left and right environments for each group and joining them at the target sites. For $n_j$ targets, the resulting cost is $O[(N+n_j)D^2]$ per group.
For the RBM, flipping the spins in $F$ changes each of the $M=\alpha N$ hidden fields by
$-2\sum_{q\in F}\mathcal W_{hq}\sigma_q$.
With the original hidden fields cached, the corresponding ratio costs
$\mathcal{O}(M|F|)$ operations, multiplied by $|G|$ for the point-group projection.

\item \emph{Path length:}
Although the flip sets generated by $\hat O(t)$ remain spatially compact in two dimensions, the one-dimensional MPS ordering separates some neighboring sites. With the snake path used here, neighbors in adjacent rows can be almost $2L$ sites apart. A flip set extending over two or three rows therefore has a typical path span $\ell\sim2L$--$3L$, or tens of matrices on an $8\times8$ lattice.

\item \emph{Cost ratio:}
Both routes evaluate the same flip groups, whose number is fixed by $\hat O(t)$, so their leading cost ratio per sample can be estimated from the cost per group. Using $M=\alpha N$,
\begin{equation}
\frac{\operatorname{cost}_{\rm MPS}}
     {\operatorname{cost}_{\rm NQS}}
\simeq
\frac{\ell D^2}{|G|\,M\,|F|}
=
\frac{\ell}{N}\,
\frac{D^2}{|G|\,\alpha\,|F|}.
\label{eq:mps-cost}
\end{equation}
On $8\times8$, with $D=2000$, $\alpha=8$, $|G|=1$ (the band state is not point-group projected), a typical span $\ell\simeq2L$--$3L=16$--$24$ and the conservative value $|F|=w_{\max}=8$, \cref{eq:mps-cost} gives $(1.6$--$2.3)\times10^4$: about $10^8$ operations for an MPS ratio against $4\times10^3$ for the RBM. Because $|F|\le w_{\max}$, groups with fewer flipped sites have a larger ratio.

In the $x$ channel, the flipped MPS environments must be joined at every target site. The effective sweep then spans $\mathcal{O}(N)$ sites, and the factor $\ell/N$ in \cref{eq:mps-cost} is replaced by $(N+n_j)/N\ge1$. However,
the NQS cost also grows with the target sites, to $\alpha N(|F|+n_j)$, so the ratio stays at about $2\times10^4$, in agreement with the measured $1.9$--$2.6\times10^4$ (\cref{app:mps}).

More extensive reuse of partial contractions among groups with overlapping flip patterns could reduce the prefactor, but it would not remove the $D^2$ dependence. Even an optimistic reduction by the typical span $2L$--$3L$ would leave an $8\times8$ MPS sample of order $10^3$ times more expensive than an NQS sample.

\end{itemize}

\subsection{PP-NQS versus a DMRG ground state with sampled MPS (PP-MPS)}
\label{app:mps}

\begin{figure*}[t]
\centering
\includegraphics[width=0.85\linewidth]{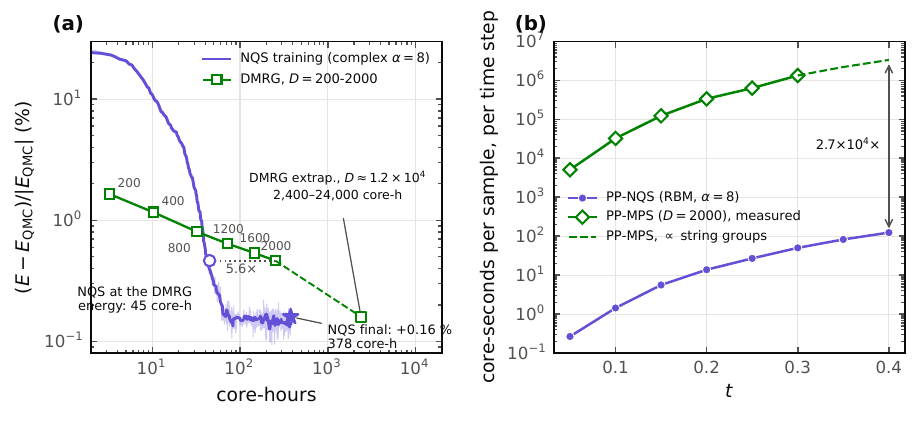}
\caption{Cost on the 8$\times$8 square lattice. (a) Ground state: relative energy error against QMC \cite{Sandvik1997} as a function of
core-hours, for DMRG ($D=200$--2000, six sweeps per stage, 64 cores) and for the training of the NQS used in the bands (complex
$\alpha=8$ with the spin penalty, 32 threads); open circle: the NQS at the final DMRG energy (45 core-hours), joined by the dotted line to the DMRG point of the same accuracy (252
core-hours, 5.6 times more); star: the final NQS,
$+0.16\,\%$ (378 core-hours). Dashed, ending at the square: DMRG extrapolated to $+0.16\,\%$ ($D\approx1.2\times10^4$), placed at 2400 core-hours
(time per stage $\propto D^{1.7}$, as measured); with the asymptotic $D^3$ scaling it would cost 24000. (b) Contraction: core-seconds per sample at each time step for the
stored $\hat O(t)$ of the 8$\times$8 square lattice ($10^{-6}$ and $w_{\max}=8$), both channels: PP-NQS (complex $\alpha=8$, measured) and PP-MPS with the
$D=2000$ ground state (measured to $t=0.30$ on 64 cores with 64 samples per step, timed on a random 2\,\% of the string groups and
scaled; dashed: the measured cost per string group at $t=0.30$,
1.71 core-seconds, times the number of groups). Arrow: the ratio at $t=0.40$.}
\label{fig:app-cost}
\end{figure*}

We now compare the two routes on the 8$\times$8 torus: the cost of the ground state, the cost of one sample, and the total cost at the accuracy of the bands. The 4$\times$4 lattice, where $D=256$ is exact, serves as a check.
\paragraph{Ground state on the 8$\times$8 torus:} The lattices are periodic in both directions. An MPS orders the sites along a line, so the
periodic bonds become long-range in that order and the cut through the torus is twice as long as on a cylinder. The entanglement an MPS must carry, and with it $D$, grows accordingly. $U(1)$ symmetry reduces the cost per $D$ but not the $D$ required. On 8$\times$8 the schedule $D=200$, 400, 800, 1200, 1600, 2000 with six sweeps per stage (ITensors~\cite{ITensor2022}, $U(1)$) takes 3.9\,h on 64 cores, 252 core-hours, and ends $+0.46\,\%$ above the QMC energy
\cite{Sandvik1997} (truncation error $1.4\times10^{-4}$; $+1.65$, 1.17, 0.80, 0.64, 0.54\,\% at smaller $D$'s). The NQS used for the
8$\times$8 bands (complex $\alpha=8$ with the spin penalty) reaches the same $+0.46\,\%$ after 108 iterations, 45 core-hours, about 5.6
times less, and $+0.16\,\%$ (independent check, $\langle S^2\rangle=0.058$) after its full training, 378 core-hours, most of it spent on
the last $0.04\,\%$ and on the total spin. For $D\ge800$ the DMRG error falls as $D^{-0.60}$, so $+0.16\,\%$ would need $D\approx1.2\times10^4$:
2400 core-hours if the time per stage keeps its measured growth, $\propto D^{1.7}$, and 24000 if it grows as $D^3$
(\cref{fig:app-cost}a), against 378 for the NQS.

\paragraph{Cost per sample on 8$\times$8:} With the $D=2000$ ground state and the same stored $\hat O(t)$ as the PP-NQS bands (\cref{fig:app-cost}b; both channels,
timed at every step with 64 perfect samples, one per thread, on a random 2\,\% of the string groups and scaled to all groups;
the work per sample hardly depends on the configuration), one MPS sample costs $5.1\times10^3$ core-seconds at $t=0.05$,
$3.4\times10^5$ (93 core-hours) at $t=0.20$, $6.3\times10^5$ (176 core-hours) at $t=0.25$ and $1.3\times10^6$ (371 core-hours) at
$t=0.30$, 1.9--2.6$\times10^4$ times the NQS sample. Carried through all steps to $t=0.30$, one MPS sample costs 685 core-hours against
99 core-seconds for the NQS. The MPS cost per string group is nearly constant, 1.45--1.71 core-seconds, so the cost follows the number
of groups, and the amplitude ratios, not the drawing of configurations, set it (\cref{sec:mps-sampled}). Extrapolated, one MPS sample costs about 930 core-hours at $t=0.40$, $2.7\times10^4$ times the NQS.
Our MPS kernel uses dense matrix--vector products; block-sparse or batched kernels would lower this prefactor, but not its $D^2$ scaling.

\paragraph{Samples and total cost on 8$\times$8:} The number of samples a result needs is set by the variance of the estimator, $\Var K_j\le1$, not by the size of the
Hilbert space: the production 8$\times$8 square-lattice bands use $1.9\times10^5$ samples per time (a fraction $10^{-13}$ of the
$S^z=0$ sector) and give line errors of 0.003\,$J$ at M and 0.01--0.05\,$J$ elsewhere, which fall as $N_s^{-1/2}$.
The bound holds for both routes, and for two states this close to the ground state the per-sample variances are similar.
Perfect sampling gives independent configurations, whereas a Markov chain does not, so for the same error the NQS
needs $2\tau_{\rm int}$ times more samples. Measured with the production sampler, $2\tau_{\rm int}\approx1$ for the
local energy, 1.2--1.7 for $S(X)$, and 2.4--4.9 for $S(M)$, the slowest (staggered) mode, largest on the frustrated 6$\times$6 state
(acceptance 0.11). The MPS route therefore needs about $0.4$--$1.9\times10^5$ independent samples for the same errors; at 685 core-hours per sample carried to
$t=0.30$, that is $10^7$--$10^8$ core-hours, against $5\times10^3$ for the NQS contraction. Even $10^4$ MPS samples would cost $6.8\times10^6$ core-hours.
A direct equal-accuracy run on 8$\times$8 is therefore out of reach for the MPS route.

\paragraph{Check on 4$\times$4:} On 4$\times$4, $D=256$ represents the ground state exactly, and both routes contract the same $\hat O(t)$.
The PP-MPS correlators agree with the exactly contracted operator within 0.63 standard errors, and an MPS sample costs 1.2--3.3 times an NQS sample
(3.3 at $t=0.05$, falling to 1.2 at $t=0.30$).
PP-MPS with 2000 independent samples per time places the lowest line at every momentum within 0.10\,$J$ of exact time evolution.
PP-NQS with 2000 Markov-chain samples is not reliable at M: two independent runs give 0.50(12) and 0.591(4)\,$J$, as
expected from $2\tau_{\rm int}\approx3$ at M. With 16000 samples (8 tasks of 2000) PP-NQS places every line within 0.023\,$J$
(X 2.723(47) against 2.722\,$J$), and its correlators deviate from exact time evolution by a median of 0.0039,
against 0.0079 for PP-MPS. At M both routes give the same line, 0.575(2)\,$J$ (PP-NQS) and 0.575(5)\,$J$ (PP-MPS) against 0.587\,$J$, so the remaining
0.012\,$J$ comes from the propagation and the fit window, not from the state.
The NQS run used 8 times the samples and 2.4--6.7 times the contraction cost of the MPS run, for line errors 4 times smaller, so on 4$\times$4
neither route is clearly cheaper at equal accuracy. The advantage of the NQS on 8$\times$8 comes from the ground state that the MPS needs on the torus and from the $D^2$ cost of its amplitude ratios.

\section{Error budget and validation}
\label{sec:budget}
Five sources of error enter a band energy (\cref{tab:budget}).
Each source has its own control, and the errors are not combined into a single generic error bar.
\begin{table*}[t]
\centering\small
\begin{tabular}{p{0.13\linewidth}p{0.3\linewidth}p{0.5\linewidth}}
\toprule
source & origin & control \\
\midrule
ansatz & finite $\alpha$, symmetry and sign restrictions & $\operatorname{var}(E)/N$, $\langle S^2\rangle$, energy relative to a named reference. \\
optimization & parameters not at the optimum & independent check on fresh samples; longer training \\
Monte Carlo & finite, correlated samples & independent tasks; jackknife; $N_s$ sweep; agreement between seeds \\
propagation & $\delta t$, cutoff $\varepsilon$, weight cap $w_{\max}$ & $w_{\max}=6\to8$ (TFIM, square Heisenberg), $w_{\max}=8\to10$ (16-site bilayer, $6\times6$ at $J_2/J_1=0.5$), $w_{\max}=6\to8\to10$ with the exact state (4$\times$4 $J_1$--$J_2$); exact 4$\times$4 evolution \\
extraction & finite time window & shorter window; rank 1/2/3, pencil, filter diagonalization; exact 4$\times$4 test; norm rule \\
\bottomrule
\end{tabular}
\caption{Sources of error in a band energy and their controls.}\label{tab:budget}
\end{table*}
Each layer of the calculation is tested against a reference before the next layer is trusted.
\begin{enumerate}
\item Cached ratios agree with brute-force amplitude ratios to $10^{-13}$.
\item Analytic logarithmic derivatives $O_p$ agree with finite differences.
\item Monte Carlo energies agree with the exact energy of the same network on small lattices.
\item Energies and fidelities are compared with exact diagonalization.
\item The per-sample contraction kernel agrees with a brute-force sum over the same strings to $4.7\times10^{-14}$, including the pair product.
\item Truncated propagation agrees with exact Trotter dynamics at a tight cutoff.
\item The identities $C_c(0)=1$ and, for a singlet, $C(\Gamma,t)=0$ are satisfied.
\item Results are checked for their dependence on $\alpha$, $N_s$ and $\delta t$, and on $w_{\max}$ where the cost allows.
\end{enumerate}

\subsection{Trotter step}
\label{sec:trotter}
The step $\hat O(t+\delta t)=e^{iH\delta t}\hat O(t)e^{-iH\delta t}$ is approximated by the symmetric (Strang) product.
It consists of a sweep over the terms in a fixed order, each with angle $\phi=h_Q\delta t/2$, followed by a sweep in the reverse order.
Each rotation $e^{i\phi Q}\,\cdot\,e^{-i\phi Q}$ is applied with PauliOperators.jl.
The symmetric product is time reversible, so by the Baker--Campbell--Hausdorff expansion its local error contains no $\delta t^2$ term and starts at $\mathcal{O}(\delta t^3)$, through nested commutators of the terms.
Over $t/\delta t$ steps the global error is therefore $\mathcal{O}(t\,\delta t^2)$.
We use $\delta t=0.05$ ($0.025$ for the TFIM).
On \(4\times4\), where the Strang product can be evaluated without truncation, the production step \(\delta t=0.05\) changes the correlators by an RMS of \(0.002\)--\(0.003\) over the sites relative to \(\delta t=0.005\).
The rank-2 lowest lines fitted to the $\delta t=0.05$ Strang product and to the exact evolution $e^{-iHt}$ of the exact ground state differ by a median of $0.005\,J$ and at most $0.02\,J$ (all momenta of the 4$\times$4 lattice at $J_2/J_1=0.2$ and 0.5, windows $t\le0.25$--0.40).
We therefore fix \(\delta t=0.05\) in the production calculations and, for some of the systems, test the truncation separately by varying \(w_{\max}\). Because truncation is applied after each elementary rotation, convergence in \(\delta t\) and \(\varepsilon\) must otherwise be performed jointly.
The terms are applied in an order sorted by Pauli string, so the $XX$, $YY$ and $ZZ$ rotations of one bond are not applied consecutively.
Consequently, a Trotter step is not $SU(2)$ invariant, although each bond factor $e^{i\phi(XX+YY+ZZ)}$ alone would be.
This breaks the equivalence of the spin channels at $\mathcal{O}(\delta t^2)$, and on 4$\times$4 the lines obtained from $C^{xx}$ and $C^{zz}$ differ by 0.004\,$J$.
Spin contamination of the approximate ground state can also split the channels.
Both effects are absorbed by the isotropic average of \cref{eq:Ciso}.

\subsection{Truncation of the operator}
\label{app:truncation}
After every rotation, the sum is truncated by a composite rule.
Strings with $|c_P|<\varepsilon$ (coefficient cutoff) or with Pauli weight $|P|>w_{\max}$ (weight cap) are discarded, where the Pauli weight is the number of non-identity sites of the string.
Production calculations use $\varepsilon=10^{-6}$ or $2\times10^{-6}$ and $w_{\max}=8$ or 10 ($w_{\max}=6$ for the TFIM).

Each rotation preserves the Hilbert--Schmidt norm, $\|e^{i\phi Q}Pe^{-i\phi Q}\|_2=\|P\|_2$.
Starting from $\hat O(0)=\hat O_c$, the norm deficit
\begin{equation}
\Delta_{\rm HS}(t)=1-\sum_P|c_P(t)|^2
\label{eq:norm}
\end{equation}
is therefore exactly the Hilbert--Schmidt weight discarded up to time $t$.

For a single truncation $\hat O_{\rm tr}(t)=\hat O(t)-D$, with $D=\sum_{P\in\mathcal D}c_PP$ the discarded strings, the error of any correlator is bounded by $|\bra\psi D\hat O_j\ket\psi|\le\sum_{P\in\mathcal D}|c_P|$, because every string has operator norm 1.
The error introduced by a truncation at an earlier step is subsequently evolved by unitary rotations, which leave its operator norm unchanged.
For truncations made after every rotation, the same bound therefore holds with the sum extended over all strings discarded along the trajectory.
With millions of discarded strings this bound is valid but far too loose to be useful, and for some of the systems the truncation is instead tested empirically.
The norm deficit shows when the truncation acts, but it can understate its effect on a correlator.
On 6$\times$6 at $t=0.35$, the strings that $w_{\max}=6$ discards and $w_{\max}=8$ keeps carry 4\,\% of the norm but 24\,\% of $C(X,t)$.
For some of the systems the truncation error is therefore measured directly, by comparing weight caps at fixed cutoff: $w_{\max}=6$ and 8 for the TFIM and the square lattice, and $w_{\max}=8$ and 10 for the 16-site bilayer and the $6\times6$ lattice at $J_2/J_1=0.5$. On the $4\times4$ $J_1$--$J_2$ lattice at $J_2/J_1=0.2$, $0.3$ and $0.5$, we isolate the truncation completely: operators truncated at $w_{\max}=6$, 8 and 10 (cutoff $10^{-6}$) are contracted with the exact ground state and fitted with the same rank-2 extraction as the production data, and compared with the untruncated Trotter product. At $w_{\max}=8$, truncation moves the lines by at most a few hundredths of $J$ over $t\le0.30$. Over longer windows it pulls most lines down, and in the frustrated cases it acts most strongly on the slow, high-weight line at M, which falls by $0.2$--$0.3\,J$ at $t\le0.40$ for $J_2/J_1=0.3$ and $0.5$ while the other lines move by about $0.1\,J$ or less. At $w_{\max}=6$ the M line already falls by $0.25$--$0.5\,J$ at $t\le0.30$, and at $w_{\max}=10$ every line at $J_2/J_1=0.5$ stays within $0.03\,J$ of the untruncated result through $t\le0.35$. Because the 16-site operator wraps around the torus early, this test shows the mechanism rather than the size of the shift on the larger lattices.
\Cref{tab:norm} lists, for every production operator, the lattice sizes, the truncation and the fraction of the Hilbert--Schmidt norm retained at the end of the windows used.

\begin{table}[t]
\centering
\footnotesize
\setlength{\tabcolsep}{4pt}
\begin{tabular}{@{}l c l c c@{}}
\toprule
 & & & \multicolumn{2}{c}{retained norm} \\
\cmidrule(l){4-5}
system & \(L\) & truncation & \(t=0.25\) & \(t=0.30\) \\
\midrule
TFIM, \(g=g_c\) & 8--30 & \(10^{-6}+w_6\) & 1.0000 & 1.0000 \\
2D Heisenberg & 8 & \(10^{-6}+w_8\) & 0.9996 & 0.9972 \\
 & 10 & \(2\times10^{-6}+w_8\) & 0.9995 & 0.9970 \\
Heisenberg bilayer, \(J_\perp=J\) & 6, 8, 10 & \(10^{-6}+w_8\) & 0.9964 & 0.9827 \\
 & 16 sites & \(10^{-6}+w_8\) & 0.9986 & 0.9925 \\
 & 16 sites & \(10^{-6}+w_{10}\) & 0.9997 & 0.9986 \\
\multicolumn{5}{@{}l}{\(J_1\)--\(J_2\)} \\
\quad \(J_2/J_1=0.20\) & 6, 8 & \(10^{-6}+w_8\) & 0.9996 & 0.9975 \\
\quad \(J_2/J_1=0.30\) & 6, 8 & \(10^{-6}+w_8\) & 0.9995 & 0.9969 \\
\quad \(J_2/J_1=0.50\) & 6 & \(10^{-6}+w_{10}\) & 0.9990 & 0.9959 \\
 & 10 & \(2\times10^{-6}+w_{10}\) & 0.9983 & 0.9944 \\
\bottomrule
\end{tabular}
\caption{Fraction of the Hilbert--Schmidt norm
\(\mathcal N_{\mathrm{ret}}(t)=\sum_P|c_P(t)|^2\) retained by the truncated \(x\)-channel operator; the \(z\)-channel values agree within \(10^{-4}\).
Where several sizes are listed, their fractions agree to the precision shown.
\(\varepsilon+w_n\) denotes a coefficient cutoff \(\varepsilon\) with a Pauli-weight cap \(w_{\max}=n\).
For the \(10\times10\) square-lattice operator the fraction is 0.988 at \(t=0.35\) and 0.968 at \(t=0.40\); for the \(6\times6\) operator at \(J_2/J_1=0.5\), 0.985 at \(t=0.35\). For the \(10\times10\) operator at \(J_2/J_1=0.5\) the fraction is 0.9850 at \(t=0.35\) and 0.9651 at \(t=0.40\); for \(8\times8\) at \(J_2/J_1=0.3\), 0.9875 and 0.9643. For the bilayer it is about 0.96 at \(t=0.35\).
The TFIM operator (\(Z\) channel, time step \(0.025\)) keeps 0.9995 at the end of its window, \(t=0.5\).}
\label{tab:norm}
\end{table}

\subsection{Validation on 16 sites}
\label{app:16sites}
\begin{table*}[t]
\centering\small
\begin{tabular}{@{}l l c c c c@{}}
\toprule
system & state & $\Delta E/|E|$ & $\langle S^2\rangle$ & fidelity & PP-NQS vs exact, $t\le0.30$: median / largest \\
\midrule
TFIM, $g=g_c$ & real RBM, $\alpha=4$ & $<0.002\,\%^{a}$ & -- & -- & 0.033 / 0.051\,$J$ \\
2D Heisenberg & C$_{4v}$, complex $\alpha=8$ & $+0.0002\,\%$ & 0.000 & 1.00000 & 0.015 / 0.023\,$J$ \\
Heisenberg bilayer, $J_\perp=J$ & C$_{4v}$, complex $\alpha=8$ & $+0.0009\,\%$ & 0.001 & 0.99999 & 0.024 / 0.10\,$J$ \\
$J_1$--$J_2$, $J_2/J_1=0.2$ & real RBM, $\alpha=4$, Marshall prior & $+0.10\,\%^{a}$ & -- & -- & 0.018 / 0.052\,$J$ \\
$J_1$--$J_2$, $J_2/J_1=0.3$ & C$_{4v}$, complex $\alpha=8$ & $+0.004\,\%$ & 0.000 & 0.99995 & 0.013 / 0.041\,$J$ \\
$J_1$--$J_2$, $J_2/J_1=0.5$ & C$_{4v}$ RBM $\times$ pair product, $\alpha=8$ & $+0.157\,\%$ & 0.004 & 0.9975 & 0.015 / 0.151\,$J$ \\
\bottomrule
\end{tabular}
\caption{Trained states on 16 sites against exact diagonalization (Schulz, Ziman and Poilblanc for $J_1$--$J_2$ \cite{SchulzZimanPoilblanc1996}; our Lanczos otherwise) and the accuracy of the lowest lines: PP-NQS against the exact time evolution of the exact ground state, both with rank-2 PSD-Prony on $t\le0.30$. $^{a}$From the sampled training energy; these two states were not checked against the exact wavefunction.
Samples per time step: TFIM 80000 ($C^{zz}$ only); 2D Heisenberg and $J_2/J_1=0.3$ 16000; $J_2/J_1=0.5$ 28000 ($C^{xx}$) and 32000 ($C^{zz}$); bilayer 8000 per channel; $J_2/J_1=0.2$ 8000 in a single task, so its lines carry no bootstrap errors.
}
\label{tab:4x4}
\end{table*}

\begin{figure*}[t]
\centering
\includegraphics[width=0.72\linewidth]{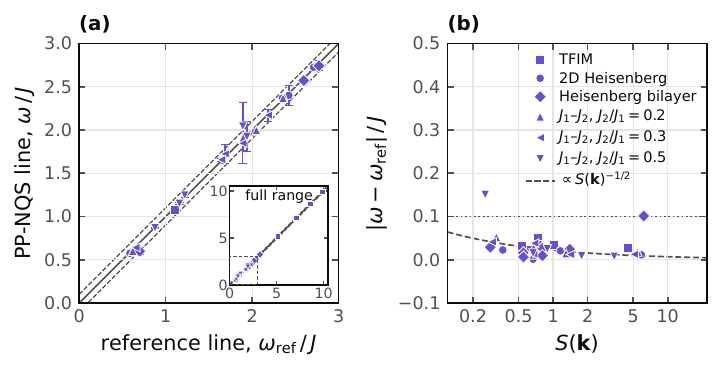}
\caption{Accuracy on 16-site lattices, where exact dynamics is available.
The reference is the exact time evolution of the exact ground state, analyzed in the same way as the PP-NQS data (two-line fit, $t\le0.30$).
(a)~PP-NQS excitation energies plotted against the reference values for all six model settings, with statistical error bars. The dashed lines mark deviations of $\pm0.1\,J$, and the inset shows the full range.
(b)~Absolute deviation plotted against the weight $S(\mathbf k)$ of the same momentum. The dashed curve is $\propto S(\mathbf k)^{-1/2}$, which is the expected scaling of the sampling error, so that momenta with more weight are more accurate.
The states and sample counts are listed in \cref{tab:4x4}.}
\label{fig:accuracy}
\end{figure*}

For each model of the 16-site validation (Sec.~S4\,B), a variational state is trained from a cold start, and PP-NQS is compared with the exact evolution of the exact ground state, using the same spectral extraction.
\Cref{tab:4x4} lists the 16-site states and line errors, and \cref{fig:accuracy} shows every line against its reference and its deviation against $S(\mathbf k)$.

\subsection{Accuracy and spectral weight}
\label{sec:res-accuracy}
These benchmarks measure the combined effects of ground-state and fitting errors.
They provide an empirical accuracy scale for the production calculations, rather than a general error bound inferred from the variational energy alone.
Across the momenta with exact references (\cref{fig:accuracy}), the accuracy tracks spectral weight more closely than model or excitation frequency.
For $S(\mathbf k)\ge0.5$, the PP-NQS excitation energy is within $0.1\,J$ of the reference in all but one case, the Goldstone-like line $(\pi,\pi,\pi)$ of the bilayer ($0.10\,J$, of which $0.08\,J$ is operator truncation; Sec.~S3\,B), with typical deviations of about $0.02\,J$ across energies ranging from the $1\,J$ critical TFIM gap to its $10\,J$ zone-boundary excitation.

Weak momenta are less accurate, consistent with the sampling error scaling as $\sqrt{N/[N_sS(\mathbf k)]}$ (\cref{sec:variance}).
The largest deviation from the exact signal fitted the same way is $0.15(28)\,J$, at $(\pi/2,0)$ for the $4\times4$ $J_1$--$J_2$ model at $J_2/J_1=0.5$, where $S(\mathbf k)=0.26$.
This deviation is within the statistical uncertainty.

As noted in \cref{sec:intro}, a low variational energy does not by itself make a state reliable for dynamics, and three cases in this work show how it can fail.
Spin-contaminated $\alpha=4$ states on $8\times8$, whose admixed components relax into lower levels, place more than half of the weight at M at $\omega<0$ (Secs.~S3\,E and~S7\,D).
On $4\times4$ at $J_2/J_1=0.5$, an $\alpha=4$ RBM that stays too close to the Marshall sign misses the weak $(\pi/2,0)$ line, which the pair-product state recovers (\cref{fig:app-marshall,tab:app-ansatz}).
On the $30\times30$ TFIM at $g_c$, adding a uniform Jastrow factor changes $E/N$ by less than $3\times10^{-6}$ but shifts $S^{zz}(\Gamma)$ from $26$ to $34$; with further training the production state settles at $28.9(3)$.
Every state is therefore checked as described in \cref{sec:res-protocol}, using long, well-mixed Monte Carlo chains. Weight at negative frequency (\cref{eq:lines}) flags a poor state at no extra cost. Where exact-state or published QMC results are available, we compare the correlators directly.

\subsection{The exact real-time signal on 6$\times$6 at $J_2/J_1=0.5$}
\label{app:exact6}
The real-time signal itself can be tested on the $6\times6$ lattice at $J_2/J_1=0.5$, where the exact spectrum is known from Lanczos diagonalization~\cite{FerrariBecca2018}.
We digitized this spectrum from Fig.~5 of the Supplemental Material of Ref.~\cite{FerrariBecca2018}, where one pixel corresponds to about $0.014\,J$, and rebuilt the exact $C(\mathbf k,t)$ from the intensity profile at each momentum. We compare it with the PP-NQS data ($t\le0.35$, $w_{\max}=10$).
Over the whole window, the two differ by at most $0.055\,C(\mathbf k,0)$ at all nine momenta, including the two weakest, $(\pi/3,\pi/3)$ and $(0,\pi/3)$, next to $\Gamma$.
The first moment, obtained from the initial slope of the imaginary part, agrees within $0.05\,J$ at the strong momenta.
At the strongest momenta, the residual is larger than the sampling error, so the agreement is at the level of a few percent rather than within the statistical error everywhere; this residual also contains the digitization error.

Fitting the exact signal with the same rank-2 PSD-Prony over the same window gives the lines that any method limited to this window would report, and the PP-NQS lines agree with them within $1.3$ combined standard errors (PP-NQS and the fit of the exact signal) at eight of the nine momenta. At M, the difference is $0.04\,J$.
The remaining differences from the exact lowest lines, $0.1$--$0.3\,J$ at X, $(\pi,\pi/3)$ and the two momenta between $\Gamma$ and $\mathrm X'$, are therefore present in the exact signal as well: either two lines lie too close together, or the lowest line carries less than half of the weight, for a window $t\le0.35$ to separate them.
A window scan of the exact signal recovers these lines within $0.03\,J$ only for $t\approx1$--$1.5$ with rank 4--5.

\begin{table*}[t]
\centering
\footnotesize
\setlength{\tabcolsep}{5pt}
\begin{tabular}{@{}l l l l l l@{}}
\toprule
model & lattice (PP-NQS / ref.) & quantity & PP-NQS & reference & source \\
\midrule
TFIM, $g=g_c$ & $24\times24$ / $24\times24$ & gap $\Delta(\Gamma)$ & $0.208(7)$ & $0.212$ & CNN \cite{MendesSantos2023} \\
 & $30\times30$ / -- & gap $\Delta(\Gamma)$ & $\le0.183(5)$ & -- & \\
\midrule
2D Heisenberg & $8\times8$ / $8\times8$ & $\omega(\pi,0)$ & $2.41(2)$ & $2.27^{a}$; $2.29$ & QMC \cite{SandvikSingh2001}; \cite{Shao2017} \\
 & & $\omega(\pi/2,\pi/2)$ & $2.58(1)$ & $2.44^{a}$; $2.49$ & QMC \cite{SandvikSingh2001}; \cite{Shao2017} \\
 & & $\omega(\pi,0)/\omega(\pi/2,\pi/2)$ & $0.935(7)$ & $0.93^{a}$; $0.92$ & QMC \cite{SandvikSingh2001}; \cite{Shao2017} \\
 & -- / $L\to\infty$ & $\omega(\pi,0)/\omega(\pi/2,\pi/2)$ & -- & $0.914$; $0.88$--$0.90$ & series \cite{ZhengOitmaaHamer2005}; QMC \cite{SandvikSingh2001,Shao2017} \\
 & $10\times10$ / $10\times10$ & $S(\pi,\pi)/N$ & $0.0538(3)$ & $0.0531$ & QMC \cite{Sandvik1997} \\
\midrule
Heisenberg bilayer, & $2\times10\times10$ / $2\times20\times20$ & $\omega(\pi,\pi,0)$ & $2.56(10)$ & $2.34^{b}$ & QMC + SAC \cite{Lohofer2015} \\
$J_\perp=J$ & & $\omega(\pi,0,\pi)$ & $2.94(7)$ & $2.87^{b}$ & QMC + SAC \cite{Lohofer2015} \\
 & & $\omega(\pi,0,0)$ & $2.91(18)$ & $2.83^{b}$ & QMC + SAC \cite{Lohofer2015} \\
 & & median $\omega-\omega_{\rm QMC}$ & $0.05$ & -- & \\
\midrule
$J_1$--$J_2$, $J_2/J_1=0.2$ & $8\times8$ / -- & $\omega(\pi,0)$ & $1.35(18)$ & $(2.25$; $1.07)^{c}$ & VMC at 0; 0.3 \cite{FerrariBecca2018} \\
 & & $\omega(\pi/2,\pi/2)$ & $2.16(10)$ & $(2.39$; $1.92)^{c,d}$ & VMC at 0; 0.3 \cite{FerrariBecca2018} \\
$J_1$--$J_2$, $J_2/J_1=0.3$ & $8\times8$ / $22\times22$ & $\omega(\pi/2,\pi/2)$ & $1.94(4)^{e}$ & $1.92^{d}$ & VMC \cite{FerrariBecca2018} \\  & & $\omega(\pi,0)$ & $1.13(7)^{e}$ & $1.07$ & VMC \cite{FerrariBecca2018} \\
$J_1$--$J_2$, $J_2/J_1=0.5$ & $6\times6$ / $6\times6$ & $\omega(\pi,\pi)$ & $0.48(1)$ & $0.47$ & Lanczos \cite{FerrariBecca2018}; NQS \cite{ChenHeyl2024} \\
 & & $\omega(2\pi/3,\pi/3)$ & $1.50(3)$ & $1.43$ & Lanczos \cite{FerrariBecca2018} \\
 & & $\omega(\pi,0)$ & $0.93(3)$ & $0.74$, $1.33^{f}$ & Lanczos \cite{FerrariBecca2018} \\
 & $10\times10$ / $10\times10$ & $E/N$ relative to ref. & $+0.24\,\%$ & 0 & VMC \cite{NomuraImada2021} \\
  & $10\times10$ / -- & $\omega(\pi,0)$ & $0.97(9)$ & $(0.44;\ 0.36)^{g}$ & VMC at 0.45; 0.55 \cite{FerrariBecca2018} \\
 & & six further momenta$^{h}$ & within $2\sigma$ of & $(0.45;\ 0.55)^{g}$ & VMC at 0.45; 0.55 \cite{FerrariBecca2018} \\
 & $10\times10$ / $10\times10$ & $\omega(\pi,\pi)$, soft mode & $0.19(4)$ & $0.221(2)^{i}$; $0.216(3)$ & NQS \cite{ChenHeyl2024}; VMC \cite{FerrariBecca2020} \\
 & $10\times10$ / -- & $\langle\omega\rangle_{\rm M}$ (first moment)$^{j}$ & $0.46(3)$ & -- & \\ 
\bottomrule
\end{tabular}
\caption{Comparison of PP-NQS with published results. SAC denotes stochastic analytic continuation of imaginary-time QMC data. Frequencies are in units of $J$ ($J_1$ for the $J_1$--$J_2$ model). Unless noted, frequencies are from rank-2 PSD-Prony fits over $t\le0.30$. Exceptions: $t\le0.35$ for the $2\times10\times10$ bilayer and the $6\times6$ lattice at $J_2/J_1=0.5$; $t\le0.40$ for the $8\times8$ lattice at $J_2/J_1=0.3$; the TFIM gap is from $t\le0.5$, where rank 1 and rank 2 agree. Comparisons are qualitative when lattice sizes differ or the reference is variational.
$^{a}$Transverse magnon on the $L=8$ lattice, computed with a small staggered field ($h/J=0.023$) at finite temperature ($\beta J=32$); read from Fig.~2(b) of Ref.~\cite{SandvikSingh2001} ($\pm0.01\,J$). The second value is from Fig.~7(a) of Ref.~\cite{Shao2017}, without a field.
$^{b}$Digitized from Fig.~3 of Ref.~\cite{Lohofer2015} (better than $0.01\,J$).
$^{c}$ VMC at $J_2/J_1=0$ and $0.3$, bracketing $0.2$.
$^{d}$Interpolated between $(5\pi/11,5\pi/11)$ and $(6\pi/11,6\pi/11)$ on the $22\times22$ VMC dispersion of Ref.~\cite{FerrariBecca2018} ($\pm0.03\,J$).
$^{e}$ At $t\le0.35$: $1.87(12)$ and $1.13(10)\,J$.
$^{f}$ Two levels lie within the frequency resolution $\pi/t_{\max}$.
$^{g}$ No large-lattice dispersion is published at $J_2/J_1=0.5$. Parenthetical values are $22\times22$ VMC results at $J_2/J_1=0.45$ (N\'eel) and $0.55$ (gapless spin liquid), bracketing the transition near $0.48$~\cite{FerrariBecca2018}; shown for context.
$^{h}$ For $(\pi,\pi/5)$--$(\pi,4\pi/5)$, $(4\pi/5,4\pi/5)$, and $(3\pi/5,3\pi/5)$, three points lie between the VMC curves; two are within $0.5\sigma$ of the nearer curve, while $(\pi,\pi/5)$ is $2.0\sigma$ above it.
$^{i}$ Same-lattice, same-coupling gap between the $S=0$ ground state at $\Gamma$ and the lowest $S=1$ state at $\mathrm M$. It is obtained from separately trained deep residual-network states in each sector, each improved by one Lanczos step and extrapolated to zero energy variance; data are from Ref.~\cite{ChenHeyl2024}.
$^{j}$Fit-free, from the initial slope of $C(\mathrm M,t)$ (\cref{eq:spectral-centroid}); an upper bound on the lowest line with weight at M.}
\label{tab:compare}
\end{table*}

\end{document}